\documentclass[a4paper,11pt]{article}
\pdfoutput=1

\usepackage{jheppub}
\usepackage[T1]{fontenc}
\usepackage{amsmath}
\usepackage{dsfont}
\usepackage{nicefrac}
\usepackage[dvipsnames]{xcolor}
\usepackage{braket}
\usepackage{enumitem}
\usepackage{mathtools}
\usepackage{cleveref}
\usepackage{bbold}
\usepackage{slashed}
\usepackage{multirow}
\usepackage{caption}
\usepackage{float}
\usepackage{makecell}
\usepackage{tikz}
\usetikzlibrary{arrows.meta,decorations.markings,decorations.pathmorphing,positioning}

\crefname{figure}{figure}{figures}
\Crefname{figure}{Figure}{Figures}
\crefname{equation}{eq.}{eqs.}
\Crefname{equation}{Eq.}{Eqs.}

\def\ep{\epsilon}

\preprint{
\begin{flushright}
Cavendish-HEP-26/06\\
ZU-TH 68/26
\end{flushright}
}

\title{\boldmath Heavy-quark perturbative fragmentation functions and time-like matching equations at NNLO QCD}

\author[a]{Christian Biello,}
\author[b]{Terry Generet,}
\author[c]{Marco Niggetiedt}

\emailAdd{cbiello@phys.ethz.ch}
\emailAdd{terry.generet@rwth-aachen.de}
\emailAdd{marco.niggetiedt@physik.uzh.ch}

\affiliation[a]{Institute for Theoretical Physics, ETH Zurich, 8093 Zürich, Switzerland}
\affiliation[b]{Cavendish Laboratory, University of Cambridge, Cambridge CB3 0HE, UK}
\affiliation[c]{Physik Institut, Universität Zürich, CH-8057 Zürich, Switzerland}

\abstract{Based on the quantum-field-theoretic definition of perturbative fragmentation functions, we calculate for the first time the complete set of unpolarised time-like heavy-quark threshold matching equations through next-to-next-to-leading order (NNLO) in QCD. We validate our results against the literature where possible, and perform several independent checks based on renormalisation-group flows, sum rules and space-like comparisons. The new results correspond to the last missing ingredients needed for time-like evolution across heavy-quark thresholds. This work thus completes the full set of process-independent perturbative ingredients required for NNLO-accurate global fits of hadron fragmentation functions with a consistent variable-flavour-number-scheme evolution.
}


\usepackage{dowith}

\newcommand{\UpperCase}[1]{
  \expandafter\newcommand\csname bb#1\endcsname{{\mathbb{#1}}}
  \expandafter\newcommand\csname cal#1\endcsname{{\mathcal{#1}}}   
  \expandafter\newcommand\csname rm#1\endcsname{{\mathrm{#1}}}
  \expandafter\newcommand\csname bf#1\endcsname{{\mathbf{#1}}}
  \expandafter\newcommand\csname bold#1\endcsname{{\boldsymbol{#1}}}
  \expandafter\newcommand\csname hat#1\endcsname{\hat{#1}}
  \expandafter\newcommand\csname tilde#1\endcsname{\widetilde{#1}}
  \expandafter\newcommand\csname bar#1\endcsname{\overline{#1}}
  \expandafter\newcommand\csname frak#1\endcsname{\mathfrak{#1}}
  }
\DoWith\UpperCase ABCDEFGHILJKMNOPQRSTUVWXYZ\StopDoing

\newcommand{\LowerCase}[1]{
  \expandafter\providecommand\csname rm#1\endcsname{{\mathrm{#1}}}
  \expandafter\newcommand\csname bf#1\endcsname{{\mathbf{#1}}} 
  \expandafter\newcommand\csname bold#1\endcsname{{\boldsymbol{#1}}}
  \expandafter\newcommand\csname hat#1\endcsname{\hat{#1}}
  \expandafter\newcommand\csname tilde#1\endcsname{\tilde{#1}}
  \expandafter\newcommand\csname bar#1\endcsname{\bar{#1}}
  \expandafter\newcommand\csname frak#1\endcsname{\mathfrak{#1}}
  \expandafter\newcommand\csname vec#1\endcsname{\vec{#1}}
  }
\DoWith\LowerCase abcdefghijklmnopqrstuvwxyz\StopDoing

\newcommand{\R}{{\mathrm{R}}}

\renewcommand{\ep}{\epsilon}

\ifdefined\FR
  \renewcommand{\FR}[3]{F_{\R,#3}^{#1}[#2]}
\else
  \newcommand{\FR}[3]{F_{\R,#3}^{#1}[#2]}
\fi

\newcommand{\citere}[1]{Ref.~\cite{#1}}
\newcommand{\citeres}[1]{Refs.~\cite{#1}}

\usepackage[normalem]{ulem}

\usepackage{dashrule}

\begin{document}
\maketitle

\section{Introduction}
\label{sec:introduction}
	
The production of identified hadrons in high-energy collisions is described in quantum chromodynamics (QCD) using the fragmentation function (FF) formalism~\cite{Berman:1971xz}. Within this approach, the cross section for the production of a hadron factorises~\cite{Collins:1989gx} into convolutions of partonic cross sections with FFs, which encode the non-perturbative transition of a quark or gluon into the observed hadron. This is in full analogy to how parton distribution functions (PDFs) describe the transition from hadrons to partons in the initial state. Like PDFs, FFs are process independent, and their scale dependence is governed by the Dokshitzer--Gribov--Lipatov--Altarelli--Parisi (DGLAP) evolution equations~\cite{Gribov:1972ri,Gribov:1972rt,Lipatov:1974qm,Altarelli:1977zs,Dokshitzer:1977sg}, albeit with time-like rather than space-like splitting functions.

FFs, being non-perturbative objects, cannot be described within perturbation theory. However, since they are universal, they can be fitted to data, in much the same way as PDFs. For a long time, fits at next-to-next-to-leading order (NNLO) in QCD were limited to data from electron-positron annihilation, since this was the only process for which the NNLO coefficient functions were known~\cite{Rijken:1996vr,Rijken:1996npa,Rijken:1996ns,Mitov:2006wy,Blumlein:2006rr}. This has changed in recent years: the NNLO coefficient functions for semi-inclusive deep-inelastic scattering have been calculated analytically~\cite{Goyal:2023zdi, Bonino:2024qbh, Bonino:2024wgg, Goyal:2024tmo, Ahmed:2024owh, Goyal:2024emo, Bonino:2025tnf, Bonino:2025qta, Bonino:2025bqa, Haug:2025ava, Goyal:2026ccx} and numerical results have become available for hadron-collider coefficient functions as well~\cite{Czakon:2021ohs, Czakon:2022pyz, Czakon:2024tjr, Czakon:2025yti, Generet:2025bqx, Fiore:2026pot, Fiore:2026afp, Generet:2026ocb}. This progress has led to the first NNLO analyses of FFs beyond lepton-collider data~\cite{Gao:2025hlm,Gao:2025kof,Bertone:2026fnm}.

In addition to the process-dependent coefficient functions, a consistent NNLO analysis requires two sets of process-independent ingredients. The first are the time-like splitting functions, which have been known at NNLO for a while~\cite{Mitov:2006ic,Moch:2007tx,Almasy:2011eq,Chen:2020uvt}. The second are the so-called time-like threshold matching conditions, which describe the evolution of FFs across heavy-quark thresholds. At scales below the heavy-quark mass $m$, the heavy quark decouples and FFs evolve with $n_\ell$ massless quark flavours, while at scales above $m$, FFs evolve with $n_\ell+1$ massless quark flavours. As the mass threshold is crossed, the evolution is discontinuous, and the matching between the two regimes is given by the time-like matching conditions.

The evolution of PDFs requires analogous (space-like) matching conditions, which have been known at NNLO for almost three decades~\cite{Buza:1995ie,Buza:1996wv}. Recently, even the corrections of the next order have been completed~\cite{Bierenbaum:2009mv,Ablinger:2010ty,Blumlein:2012vq,Ablinger:2014lka,Ablinger:2014uka,Ablinger:2014vwa,Ablinger:2014nga,Behring:2014eya,Ablinger:2022wbb,Ablinger:2023ahe,Ablinger:2024xtt,Ablinger:2025joi}. However, the complete set of time-like matching conditions is currently only known through next-to-leading order (NLO)~\cite{Mele:1990cw,Cacciari:2005thresholds}. Of the NNLO corrections, only the matching conditions for the production of a heavy quark \cite{Melnikov:2004bm,Mitov:2004du} and, much more recently, those for the transition of a light quark to itself~\cite{Biello:2024lightquark} have been calculated so far. Because the full set of matching conditions is needed for the consistent evolution of FFs across thresholds, it has been impossible to consistently evaluate a single set of FFs across thresholds at NNLO. This shortcoming is well known~\cite{Bertone:2015cwa}. The complete set of unpolarised time-like threshold matching conditions through $\mathcal{O}(\alpha_s^2)$ is presented for the first time in this work.

We will work within the framework of the perturbative fragmentation function (pFF) formalism. pFFs are a related concept to FFs first introduced to describe the production of heavy quarks~\cite{Mele:1990yq,Mele:1990cw}. Within this framework, the cross section for producing a given massive particle, such as a heavy quark, with mass $m\gg\Lambda_\text{QCD}$ in a process with the hard scale $\hat Q\gg m$ is given, up to power corrections in $m/\hat Q$, by convolutions of massless partonic cross sections with pFFs, which describe collinear splittings producing the massive particle of interest. The mass effects are factorised into the universal pFFs, which can be calculated within perturbation theory using the quantum-field-theoretic definition of FFs~\cite{Collins:1981uw}, and can be resummed via DGLAP evolution.

This concept can be further generalised to factorise mass effects in the production of any particle, not just massive ones, such as the partonic cross section for producing a gluon in a theory with massive quarks. Such partonic cross sections are exactly those needed to describe inclusive hadron production using (non-perturbative) FFs in the presence of massive quarks, so these generalised pFFs are precisely the time-like threshold matching conditions for FFs.

The time-like matching conditions of \citeres{Cacciari:2005thresholds,Biello:2024lightquark} were, for the most part, obtained in the same way as the pFFs of \citere{Mele:1990cw}: by comparing two calculations of electron-positron annihilation, one in which the heavy quark is massive and one in which it is treated as massless.\footnote{The exception is the NLO matching condition of the gluon FF, which was instead obtained from an analysis of the heavy-quark loop contributions to the gluon self-energy~\cite{Cacciari:2005thresholds}.} While conceptually simple, this approach becomes increasingly cumbersome at higher orders. It requires the calculation of a complete cross section with a massive quark at leading power in $m/\hat Q$, including all of its process-dependent parts, only for the latter to cancel in the end. Moreover, as pointed out in \citere{Biello:2024lightquark}, extracting the gluon matching condition in this way would require the calculation of a different process, such as hadron production in Higgs-boson decays, for which the necessary massive results are not available.

Fortunately, there is an alternative. FFs can be defined in a process-independent manner as matrix elements of non-local operators~\cite{Collins:1981uw}. Starting from this definition, pFFs can be calculated directly, without reference to any particular process. This approach is well established: it was first used to compute pFFs for the production of heavy quarkonia and $B_c$ mesons~\cite{Ma:1994zt}, has been applied to Higgs-boson production~\cite{Braaten:2015ppa,Brancaccio:2021gcz}, and was used to rederive the NLO heavy-quark pFFs~\cite{Ma:1997yq}. A similar process-independent definition was used to compute the NNLO pFFs for transitions to heavy quarks~\cite{Melnikov:2004bm,Mitov:2004du}, which have since been used extensively, e.g.~to determine $B$-hadron FFs from electron-positron data~\cite{Fickinger:2016rfd,Czakon:2022pyz,Bonino:2023icn} and to describe $B$-hadron production at the LHC~\cite{Czakon:2021ohs,Czakon:2022pyz,Czakon:2024tjr} at NNLO with next-to-next-to-leading-logarithmic (NNLL) resummation of mass logarithms.

Starting from the gauge-invariant operator definition, we calculate the complete set of pFFs through NNLO in QCD. For transitions into a heavy quark~\cite{Melnikov:2004bm,Mitov:2004du} and for the transition of a light quark into itself~\cite{Biello:2024lightquark}, we find agreement with the literature. The NNLO corrections to the pFFs for all other transitions are presented here for the first time. To cross-check our results, we have verified that they satisfy the time-like DGLAP equations, obey relevant sum rules, and that they agree with the space-like matching conditions in the threshold limit. With these results, all process-independent ingredients required for the evolution of fragmentation functions across heavy-quark thresholds at NNLO are known.

The paper is organised as follows. In section~\ref{sec:paper-thresholds}, we introduce the time-like threshold matching equations. We then review the pFF formalism and the operator definitions of FFs in section~\ref{sec:paper-framework}. In section~\ref{sec:paper-representative-calculation}, we demonstrate our methodology by explicitly rederiving the pFF for the transition of a light quark to itself. The full set of pFFs is presented in section~\ref{sec:paper-results}, together with a number of cross-checks on our calculations. We conclude in section~\ref{sec:paper-conclusions}.
\section{Time-like threshold equations}\label{sec:paper-thresholds}
We consider the production of a hadron $H$, where the cross section reads~\cite{Berman:1971xz,Collins:1989gx}
\begin{align}
 \frac{\rmd\sigma_H}{\rmd x}(x,\hat Q)
&{} =\sum_a \int_x^1 \frac{\rmd z}{z} \,\frac{\rmd\hat\sigma_a}{\rmd x}\left(\frac{x}{z},\hat Q,\mu\right) \,
   \mathcal F_{a\to H}(z,\mu)
  +\mathcal O\!\left(\frac{\Lambda_\text{QCD}}{\hat Q}\right)\notag\\
 &{}=\sum_a \bigg[\frac{\rmd\hat\sigma_a}{\rmd x}\left(\hat Q,\mu\right)\otimes
   \mathcal F_{a\to H}(\mu)\bigg](x)
  +\mathcal O\!\left(\frac{\Lambda_\text{QCD}}{\hat Q}\right)\,,
 \label{eq:paper-leading-power-factorisation-NP}
\end{align}
where we used the usual definition of convolutions
\begin{equation}
[f\otimes g](x) \equiv \int_x^1\frac{\rmd z}{z}f\bigg(\frac{x}{z}\bigg)g(z) = \int_x^1\frac{\rmd z}{z}g\bigg(\frac{x}{z}\bigg)f(z) \equiv [g\otimes f](x)
\end{equation}
and $x$ is any observable linear in the hadron's momentum, such as its energy or its transverse momentum. Here, $\mathcal F_{a\to H}(z,\mu)$ is the fragmentation function for a parton \(a\) to produce a hadron \(H\) carrying a fraction \(z\) of its longitudinal momentum. Its dependence on the factorisation scale \(\mu\) is governed by time-like DGLAP evolution in the theory with a fixed number of active flavours.

The boundary conditions for this evolution above and below a heavy-quark threshold are related to each other through the matching of two different effective field theories. Indeed, at scales $\hat Q\ll m$, one typically works in a theory with only $n_\ell$ massless quark flavours. At scales $\hat Q\gg m$, one typically treats the heavy quark as massless, working in a theory with $n_\ell+1$ massless flavours. Around the heavy quark's threshold, at a scale of the order of its pole mass $m$, the transition from one effective theory to the other requires a matching procedure. We denote the theories with \(n_\ell\) and \(n_\ell+1\) active flavours by \(-\) and \(+\), respectively, below and above the threshold. We introduce the parton basis $\mathcal{S}=\{q_1,\bar q_1,\dots,q_{n_\ell},\bar q_{n_\ell},Q,\bar Q,g\}$. At a common scale $\mu$ around the mass $m$, the fragmentation functions into a hadron $H$ have to satisfy the following matching equations~\cite{Cacciari:2005thresholds,Biello:2024lightquark},
\begin{equation}
 \mathcal F^{(+)}_{a\to H}(z,m,\mu)
 =\sum_{b\in\mathcal S}[
 B_{ab}(m,\mu)\otimes\mathcal F^{(-)}_{b\to H}\!\left(\mu\right)](z),
 \qquad a\in\mathcal S,
 \label{eq:paper-threshold-matching}
\end{equation}
where \(B_{ab}\) denotes the time-like counterpart of the space-like operator matrix elements (OMEs) \(A_{ab}\), which enter the PDF matching formulae. Note that, in the case of heavy-hadron fragmentation, only the heavy quark receives a non-perturbative component, and it gives the only non-zero contribution to the sum.

As a consequence of the factorisation theorem, the matching kernels are universal:
they depend neither on the hadron $H$ nor on the hard-scattering process. 
Due to the change of the effective theory around threshold, all fragmentation functions are modified subject to the momentum and quark-number-conservation sum rules, with their matching governed by the elements of the matrix $B_{ab}$.

The matching kernels $B_{ab}$ are perturbatively calculable in terms of the heavy-quark pFFs, as we show below. This construction is parallel to that used in space-like PDF matching, where the kernels $A_{ab}$ are obtained from matrix elements of twist-two operators between on-shell massless parton states after renormalisation and collinear factorisation~\cite{Buza:1996wv}. In dimensional regularisation,
diagrams without any heavy-quark line are scaleless and vanish, so that the OMEs are
entirely determined by the contributions involving at least one heavy-quark line, which
carry the scale $m$. For $m\ll \hat Q$, we factorise the cross section for producing an identified parton $b$ into a hard cross section for producing a massless parton $a$ and a pFF $\mathcal D_{a\to b}(z,m,\mu)$. The pFF contains the heavy-quark mass dependence and describes the collinear transition from $a$ to $b$, with $z$ the fraction of the parent’s longitudinal momentum carried by $b$. The factorised cross section reads
\begin{equation}
 \frac{\rmd\sigma_b}{\rmd x}(x,\hat Q,m)
 =\sum_a \bigg[\frac{\rmd\hat\sigma_a}{\rmd x}\left(\hat Q,\mu\right) \otimes
   \mathcal D_{a\to b}(m,\mu)\bigg](x)
  +\mathcal O\!\left(\frac{m^2}{\hat Q^2}\right)\,.
 \label{eq:paper-leading-power-factorisation}
\end{equation}
We stress that the factorisation in~\cref{eq:paper-leading-power-factorisation} has the same structure as the hadronic cross sections. However, the fragmentation
functions are perturbatively calculable here, whereas their hadronic counterparts contain
non-perturbative dynamics. We can therefore expand in the strong coupling constant of the theory with $n_\ell+1$ active flavours, i.e. $\alpha_s=\alpha_s^{(n_\ell+1)}$, as follows\footnote{Note that, except where explicitly indicated, we work with an $(n_\ell+1)$-flavour strong-coupling constant throughout this work.}
\begin{align}
     \mathcal D_{a\to b}(z,m,\mu)
 =\delta_{ab}\delta(1-z)
  +\sum_{r=1}^{\infty}\left(\frac{\alpha_s(\mu)}{2\pi}\right)^r\,
    d_{a\to b}^{(r)}(z,m,\mu)\,.
 \label{eq:paper-pff-expansion}
\end{align}
Analogously to the matching of the non-perturbative process under consideration in~\cref{eq:paper-threshold-matching}, we can describe the fragmentation process at parton level across the heavy-flavour threshold
\begin{equation}
 \mathcal D_{a\to b}^{(+)}(z,m,\mu)
 =\sum_{c\in\mathcal S} \bigg[B_{ac}(m,\mu)\otimes\mathcal D_{c\to b}^{(-)}\left(\mu\right)\bigg](z)\,,
 \label{eq:paper-partonic-threshold-matching}
\end{equation}
where we denoted the fragmentation functions in the effective theory below or above threshold with a $(-)$ and $(+)$ superscript, respectively. Note that the heavy quark's mass is not neglected above threshold in the theory used to describe the pFF. In terms of the coupling, 
\(\alpha_s=\alpha_s^{(n_\ell+1)}\), the matching expansion reads
\begin{equation}
 B_{ab}(z,m,\mu)
 =E_{ab}(z)+\frac{\alpha_s}{2\pi} B_{ab}^{(1)}(z,L)
   +\left(\frac{\alpha_s}{2\pi}\right)^2 B_{ab}^{(2)}(z,L)+\mathcal O(\alpha_s^3)\,,
 \label{eq:ome-expansion}
\end{equation}
where \(E_{ab}(z)=\delta_{ab}\delta(1-z)\) describes the trivial transition at leading order. The coefficients depend on the heavy-quark mass $m$ only through the logarithm $L=\ln(\mu^2/m^2)$. 
The extraction of
the higher-order elements is immediate in dimensional regularisation. Below the threshold,
the heavy quark is absent and all corrections to the partonic pFFs $\mathcal D_{c\to b}^{(-)}$ are given by scaleless integrals, so that they reduce to the tree-level transition only, i.e. $\mathcal D_{c\to b}^{(-)}=E_{cb}$. The same holds for the purely massless contributions to $\mathcal D_{a\to b}^{(+)}$, which are identical in the two theories and therefore cancel in the matching. The only surviving contributions are those that involve at
least one heavy-quark line, which are regulated by the mass $m$. It simply follows  that the time-like threshold matching kernels are nothing but the renormalised heavy-quark pFFs,
\begin{align}
    B_{ab}(z,m,\mu)=\mathcal{D}^{\rm R}_{a\rightarrow b}(z,m,\mu)\,,
\end{align}
after ultraviolet and collinear renormalisation, and their perturbative expansions in the same coupling above threshold are equivalent,
\begin{align}
    B_{ab}^{(r)}(z,L)=d_{a\rightarrow b}^{(r)}(z,m,\mu)\,.
\end{align}
The heavy-tagged pFFs $\mathcal{D}^{\rm R}_{b\rightarrow Q}$ reproduce the perturbative initial conditions of~\citere{Melnikov:2004bm}, while the other pFFs provide the time-like threshold matching elements that were
still missing at NNLO and are the object of this manuscript. In the next section, we introduce the Collins--Soper framework and define the pFFs as cut correlators of parton fields dressed with Wilson lines, which form the basis of our computation.

\section{The framework of perturbative fragmentation functions}
\label{sec:paper-framework}

We calculate partonic fragmentation functions in a theory with $n_\ell$ massless fermion species and one heavy flavour of mass $m$. Throughout this manuscript, a generic light quark is denoted by $q$, while the heavy quark by $Q$. Ultraviolet and infrared singularities are regularised in $d=4-2\epsilon$ dimensions. The collinear singularities associated with the fragmentation process are subsequently absorbed through the usual collinear-renormalisation procedure in dimensional regularisation.

\subsection{Operator definitions}
Working in light-cone coordinates defined by two light-like vectors, $n$ and $\bar n$, with the normalisation $n\cdot \bar n=1$, we perform the usual Sudakov decomposition as follows
\begin{align}
    &p^\mu=(n\cdot p)\bar n^\mu+(\bar n\cdot p)n^\mu+p_\perp^\mu\,,\\
    &g^{\mu\nu}=\bar n^\mu n^\nu+n^\mu\bar n^\nu+g_\perp^{\mu\nu}\,,
\end{align}
with the following orthogonality properties
\begin{align}
    &n\cdot p_\perp=\bar n \cdot p_\perp=0\,,\\
    &n_\mu g^{\mu\nu}_\perp=\bar n_\mu g^{\mu\nu}_\perp=0\,.
\end{align}
For parent momentum $K$ and the observed momentum $p_b$ of the identified parton $b$, the measured momentum fraction in terms of light-cone invariants reads
\begin{align}
    z=\frac{n\cdot p_b}{n\cdot K}\,.
\end{align}
Following the Collins--Soper definition~\cite{Collins:1981uw}, we obtain the pFF from a gauge-invariant cut correlator of parton fields and future-pointing Wilson lines. Its Fourier phase fixes $n\cdot K$, while leaving the parent virtuality $K^2$ unconstrained, with the corresponding integration included in the phase-space measure. In order to identify the parton $b$, while being inclusive over the other states $X$, we use the projector $\mathcal{P}_b(p_b)=\sum_X |b(p_b)+X\rangle\langle b(p_b)+X|$. In our convention, the bare quark and gluon correlators therefore read
\begin{align}
 \mathcal D^{\rm B}_{q\to b}(z,m,\mu)
 ={}&\frac{z^{d-3}}{4N_c}
  \int\frac{\rmd\lambda}{2\pi}\,e^{-\mathrm i\lambda(n\cdot p_b)/z}
  \operatorname{tr}\!\Bigl[
    \slashed n\langle0|\psi_q(0)W_{n,F}^{\dagger}(0)
    \mathcal P_b(p_b)W_{n,F}(\lambda n)
    \bar\psi_q(\lambda n)|0\rangle\Bigr]\,,
 \label{eq:paper-quark-pff-operator}\\
 \mathcal D^{\rm B}_{g\to b}(z,m,\mu)
 ={}&\frac{z^{d-2}}{(d-2)(N_c^2-1)(n\cdot p_b)}
  \int\frac{\rmd\lambda}{2\pi}\,e^{-\mathrm i\lambda(n\cdot p_b)/z}
  (-g_{\perp\mu\nu})
  \nonumber\\[-1mm]
 &\quad\times
  \langle0|n_\alpha F_c^{\alpha\mu}(0)\,[W_{n,A}^{\dagger}(0)]_{cd}
    \mathcal \,P_b(p_b)\,
    [W_{n,A}(\lambda n)]_{de}
    n_\beta F_e^{\beta\nu}(\lambda n)|0\rangle\,.
 \label{eq:paper-gluon-pff-operator}
\end{align}
The trace operator includes the colour sum and the Dirac trace for the quark case, while the gluon correlator sums over adjoint colour and the $d-2$ physical transverse polarisations implicitly. To make the cut correlators gauge invariant, in the above definition we used Wilson lines that are future pointing,
\begin{equation}
 W_{n,R}(y)=\mathcal P\exp\!\left[
   \mathrm i g_s\int_0^\infty\rmd s\,
   n\cdot A^a(y+s n)T_R^a\right]\,,
 \label{eq:paper-fragmentation-wilson-line}
\end{equation}
where $R=F,A$ denotes the representation, which in this work is taken to be either the fundamental or the adjoint representation of $SU(N_c)$.

\subsection{Cut-diagram rules and integration of bare functions}

The operator definition gives rise to cut diagrams involving the usual QCD interactions, supplemented by specific Feynman rules for the fragmentation source and the Wilson lines, which can be derived directly from~\cref{eq:paper-quark-pff-operator,eq:paper-gluon-pff-operator}. For convenience, these additional rules, also discussed in~\citere{Braaten:2015ppa}, are collected in~\cref{fig:collins-soper-rules}. In Feynman gauge, the Wilson-line emissions should be included. When working in the light-cone gauge with $n\cdot A=0$, the diagrams with Wilson-line attachments vanish, while the gluon propagator carries an axial numerator,
\begin{align}
    D_{\mu\nu}(p)=\frac{{\rm i}d_{\mu\nu}}{p^2+\rm i 0^+}\,,\quad
    d_{\mu\nu}=-g_{\mu\nu}+\frac{p_\mu n_\nu+n_\mu p_\nu}{n\cdot p}\,.
\end{align}
We stress that a normalisation factor has to be added that differs in the quark and gluon correlators, in particular
\begin{align}
 &\mathcal C_q
 =\frac{z^{d-3}}{8\pi N_c}\,\slashed n\,,\nonumber\\
 &\mathcal C_g^{\mu\nu,ab}
 =\frac{z^{d-2}(-g_\perp^{\mu\nu})\delta^{ab}}
         {2\pi(n\cdot p_b)(d-2)(N_c^2-1)}\,.
 \label{eq:paper-cut-normalisations}
\end{align}

\begin{figure}[t]
 \centering
 \tikzset{
  cswilson/.style={thick,double,double distance=1.3pt},
  csarrow/.style={postaction={decorate,decoration={markings,
    mark=at position 0.55 with {\arrow{Latex[length=2.6mm]}}}}},
  csfermion/.style={very thick,postaction={decorate,decoration={markings,
    mark=at position 0.55 with {\arrow{Latex[length=2.2mm]}}}}},
  csgluon/.style={thick,decorate,
    decoration={coil,aspect=0.7,amplitude=2pt,segment length=5pt}},
  csoperator/.style={circle,draw,thick,fill=gray!35,
    minimum size=4.8mm,inner sep=0pt},
  cscut/.style={densely dotted,thick}
 }
 \renewcommand{\arraystretch}{1.45}
 \begin{tabular}{@{}p{0.27\linewidth}p{0.67\linewidth}@{}}
 \makebox[\linewidth][c]{%
 \begin{tikzpicture}[baseline=-1mm,x=1cm,y=1cm]
  \draw[csfermion] (0.55,0)--(0.55,0.88);
  \draw[cswilson,csarrow] (0.55,0)--(2.55,0);
  \draw[thick,-{Latex[length=2mm]}] (0.03,-0.45)--(0.43,-0.10);
  \node[csoperator] at (0.55,0) {};
  \node[font=\scriptsize,anchor=west] at (0.69,0.72) {$p$};
  \node[font=\scriptsize] at (1.65,0.32) {$K-p$};
  \node[font=\scriptsize] at (0.08,-0.66) {$K$};
 \end{tikzpicture}%
 }
 & Quark source: 1\\
 \makebox[\linewidth][c]{%
 \begin{tikzpicture}[baseline=-1mm,x=1cm,y=1cm]
  \draw[csgluon] (0.55,0)--(0.55,1.00);
  \draw[cswilson,csarrow] (0.55,0)--(2.55,0);
  \draw[thick,-{Latex[length=2mm]}] (0.03,-0.45)--(0.43,-0.10);
  \node[csoperator] at (0.55,0) {};
  \node[font=\scriptsize,anchor=west] at (0.69,0.85) {$p,\rho,c$};
  \node[font=\scriptsize] at (1.65,0.32) {$K-p$};
  \node[font=\scriptsize] at (0.08,-0.66) {$K$};
  \node[font=\scriptsize,anchor=west] at (0.82,-0.36) {$\mu,a$};
 \end{tikzpicture}%
 }
 & Gluon source: 
   \(-\mathrm i\delta_{ac}
   [(n\cdot p)g^{\mu\rho}-p^\mu n^\rho]\)\\
 \makebox[\linewidth][c]{%
 \begin{tikzpicture}[baseline=-1mm,x=1cm,y=1cm]
  \draw[cswilson,csarrow] (0,0.18)--(2.0,0.18);
  \node[font=\scriptsize] at (1.0,0.58) {$\ell$};
 \end{tikzpicture}%
 }
 & Uncut eikonal segment:
   \(\displaystyle\frac{\mathrm i}
                      {n\cdot\ell+\mathrm i0^+}\).\\
 \makebox[\linewidth][c]{%
 \begin{tikzpicture}[baseline=-1mm,x=1cm,y=1cm]
  \draw[cswilson,csarrow] (0,0)--(2.0,0);
  \draw[csgluon] (1.0,0)--(1.0,0.86);
  \fill (1.0,0) circle (1.6pt);
  \node[font=\scriptsize,anchor=west] at (1.12,0.72) {$\mu,a$};
 \end{tikzpicture}%
 }
 & Wilson-line emission:
   \(\mathrm i g_sT^a_{ij}n^\mu\) (quarks) or \( g_sf^{abc}n^\mu\) (gluons)\\
 \makebox[\linewidth][c]{%
 \begin{tikzpicture}[baseline=-1mm,x=1cm,y=1cm]
  \draw[cswilson,csarrow] (0,0.18)--(2.0,0.18);
  \draw[cscut] (1.3,-0.20)--(1.3,0.68);
  \node[font=\scriptsize] at (0.55,0.58) {$\ell$};
 \end{tikzpicture}%
 }
 & Eikonal line crossing the final-state cut with longitudinal momentum
   conservation: 
   \(2\pi\delta(n\cdot\ell)\).
 \end{tabular}
 \caption{Collins--Soper rules for the fragmentation sources and the Wilson lines.}
 \label{fig:collins-soper-rules}
\end{figure}

We can easily perform both the longitudinal and transverse integrations over the cut phase space, which reduce the results to tadpole and Euler beta integrals, as we will show in the $q\rightarrow q$ pFF in~\cref{sec:paper-representative-calculation}.

\subsection{Collinear renormalisation}
After ultraviolet renormalisation of the strong coupling, we are left with the collinear singularities arising from the fragmentation process, which are removed via time-like collinear factorisation. The renormalised pFF $\mathcal D^{\rm R}_{a\to b}$ is related to the bare one via
\begin{equation}
 \mathcal D^{\rm R}_{a\to b}(z,m,\mu)
 =\sum_{c,d} [Z_{ac}(\mu,n_\ell+1,\alpha_s^{(n_\ell+1)})\otimes
   \mathcal D^{\rm B}_{c\to d}\!\left(m,\mu\right)\otimes Z^{-1}_{db}(\mu,n_\ell,\alpha_s^{(n_\ell)})](z)\,,
 \label{eq:paper-collinear-renormalisation}
\end{equation}
where $Z_{ac}$ is the matrix in flavour space for the subtraction operator in the minimal scheme. It is built from the time-like splitting functions and admits the following perturbative expansion through NNLO~\cite{Melnikov:2004bm}
\begin{align}
 Z_{ac}(z)
 ={}&\delta_{ac}\delta(1-z)
   -\frac{\alpha_s}{2\pi}\frac{1}{\ep}P^{\rm T,(0)}_{ac}(z)-\left(\frac{\alpha_s}{2\pi}\right)^2\frac{1}{2\ep}P^{\rm T,(1)}_{ac}(z)
   \nonumber\\
 &+\left(\frac{\alpha_s}{2\pi}\right)^2\frac{1}{2\ep^2}
   \Big[
    \sum_j\bigl(P^{\rm T,(0)}_{aj}
        \otimes P^{\rm T,(0)}_{jc}\bigr)(z)
    +\beta_0P^{\rm T,(0)}_{ac}(z)
   \Big]+\mathcal O(\alpha_s^3)\,,
 \label{eq:ll-collinear-subtraction}
\end{align}
where \(P_{ij}^{{\rm T},(k)}\) denotes the \(k\)-th order time-like splitting functions in the expansion in \(\alpha_s/(2\pi)\), which were computed through $\mathcal{O}(\alpha_s^2)$ in~\citeres{Curci:1980uw,Furmanski:1980cm,Stratmann:1996hn}. In addition, the coefficient \(\beta_0(n)=(11C_A-4T_R n)/6\) is the leading term of the QCD beta function in a theory with \(n\) active fermions. By subtracting the poles in a minimal scheme, the renormalised result acquires a dependence on the scale $\mu$ at which the subtraction is performed, which is governed by the time-like DGLAP equations:
\begin{align}\label{eq:RGE}
    \frac{\rmd\mathcal D^{\rm R}_{a\to b}(z,m,\mu)}
      {\rmd\ln\mu^2}
 =\sum_c\bigg[&
   P^{\rm T}_{ac}(\mu,n_\ell+1,\alpha_s^{(n_\ell+1)})\otimes
   \mathcal D^{\rm R}_{c\to b}\!\left(m,\mu\right)\notag\\&{}-
   \mathcal D^{\rm R}_{a\to c}\!\left(m,\mu\right)\otimes P^{\rm T}_{cb}(\mu,n_\ell,\alpha_s^{(n_\ell)})\bigg](z).
\end{align}
Since the heavy-quark mass and $\mu$ are the only dimensionful quantities in the pFFs, the mass enters the pFFs only through powers of
\(L=\ln(\mu^2/m^2)\), the coefficients of which are fixed by the DGLAP equations. The mass-independent constants of the pFFs can instead be partially constrained by sum-rule properties, as we will discuss in~\cref{sec:paper-results}.
\section{Example of a two-loop perturbative fragmentation calculation}
\label{sec:paper-representative-calculation}

In this section, we show the details of the calculation of the $q\rightarrow q$ pFF as an example of pFF determination using the Collins--Soper formalism. The example shows the simplicity of this approach for computing matching conditions compared to the more convoluted extraction from physical processes as done for the same specific matching equation in \citere{Biello:2024lightquark}.

A light quark $q$ attaches to the fragmentation operator, and the momentum of the same light quark is observed. The pFF receives its first non-trivial correction at $\alpha_s^2$, with a single colour structure of $C_F T_R$. There are three types of diagrams that can contribute: the real emission of a heavy-quark pair via gluon splitting, the real emission of a gluon with a heavy-quark loop, and a purely virtual diagram with a heavy-quark-loop insertion on a virtual gluon. Of these, only the double-real and purely virtual diagrams contribute, since the real-virtual diagrams are all proportional to scaleless integrals and therefore vanish.

\subsection{Integrand construction}
\allowdisplaybreaks
\begin{figure}[t]
 \centering
 \tikzset{
   llgluon/.style={thick,decorate,
     decoration={coil,aspect=0.7,amplitude=2pt,segment length=5pt}},
   llcut/.style={densely dotted,thick,black},
   llwilson/.style={thick,double,double distance=1.5pt},
   llmidarrow/.style={postaction={decorate,decoration={markings,
     mark=at position 0.5 with {\arrow{Latex[length=2mm]}}}}},
   lllooparrows/.style={postaction={decorate,decoration={markings,
     mark=at position 0.125 with {\arrow{Latex[length=2mm]}},
     mark=at position 0.625 with {\arrow{Latex[length=2mm]}}}}},
   llwilsonarrow/.style={postaction={decorate,decoration={markings,
     mark=at position 0.25 with {\arrow{Latex[length=3.5mm,width=2.8mm]}}}}},
   llparent/.style={very thick,-{Latex[length=2.3mm]}},
   lloperator/.style={circle,draw,very thick,fill=gray!45,
     minimum size=6mm,inner sep=0pt},
   llvertex/.style={circle,fill,inner sep=1.5pt}
 }
 \begin{minipage}[t]{0.49\textwidth}\centering
 \begin{tikzpicture}[x=1.20cm,y=1.12cm]
  \draw[very thick] (-1.45,-1.18)--(-1.45,1.53);
  \draw[very thick,-{Latex[length=2.3mm]}] (-1.45,-0.44)--(-1.45,0.10);
  \draw[very thick] (1.45,1.53)--(1.45,-1.18);
  \draw[very thick,-{Latex[length=2.3mm]}] (1.45,0.10)--(1.45,-0.44);
  \draw[llwilson,llwilsonarrow] (-1.45,-1.18)--(1.45,-1.18);
  \draw[llparent] (-2.03,-1.70)--(-1.64,-1.36);
  \node[font=\small,anchor=east] at (-2.04,-1.55) {$K$};
  \draw[llparent] (1.64,-1.36)--(2.03,-1.70);
  \node[font=\small,anchor=west] at (2.04,-1.55) {$K$};
  \draw[llcut] (0,-1.52)--(0,1.76);
  \draw[llgluon] (-1.45,0.64)--(-0.537,0.08);
  \draw[llgluon] (0.537,0.08)--(1.45,0.64);
  \draw[very thick,llmidarrow]
    (-0.537,0.08)..controls (-0.499,0.429) and (-0.261,0.578)..(0,0.578);
  \draw[very thick,llmidarrow]
    (0,0.578)..controls (0.261,0.578) and (0.499,0.429)..(0.537,0.08);
  \draw[very thick,llmidarrow]
    (0,-0.418)..controls (-0.261,-0.418) and (-0.499,-0.276)..(-0.537,0.08);
  \draw[very thick,llmidarrow]
    (0.537,0.08)..controls (0.499,-0.276) and (0.261,-0.418)..(0,-0.418);
  \node[lloperator] at (-1.45,-1.18) {};
  \node[lloperator] at (1.45,-1.18) {};
  \foreach \x/\y in {-1.45/0.64,1.45/0.64,-0.537/0.08,0.537/0.08}
    \node[llvertex] at (\x,\y) {};
  \node[font=\small,anchor=east] at (-1.60,1.38) {$q(p)$};
  \node[font=\small,anchor=west] at (1.60,1.38) {$q(p)$};
  \node[font=\small,anchor=west] at (0.10,0.76) {$Q(p_1)$};
  \node[font=\small,anchor=west] at (0.10,-0.62) {$\bar Q(p_2)$};
 \end{tikzpicture}\\[1mm]
 (a) Real cut correction
 \end{minipage}\hfill
 \begin{minipage}[t]{0.49\textwidth}\centering
 \begin{tikzpicture}[x=1.20cm,y=1.12cm]
  \draw[very thick,llmidarrow] (-1.45,-1.18)--(-1.45,-0.55);
  \draw[very thick,llmidarrow] (-1.45,-0.55)--(-1.45,0.85);
  \draw[very thick,llmidarrow] (-1.45,0.85)--(-1.45,1.53);
  \draw[very thick,llmidarrow] (1.45,1.53)--(1.45,-1.18);
  \draw[llwilson,llwilsonarrow] (-1.45,-1.18)--(1.45,-1.18);
  \draw[llparent] (-2.03,-1.70)--(-1.64,-1.36);
  \node[font=\small,anchor=east] at (-2.04,-1.55) {$K$};
  \draw[llparent] (1.64,-1.36)--(2.03,-1.70);
  \node[font=\small,anchor=west] at (2.04,-1.55) {$K$};
  \draw[llcut] (0,-1.52)--(0,1.76);
  \draw[llgluon] (-1.45,-0.55)..controls (-1.85,-0.55) and (-2.08,-0.44)..(-2.08,-0.21);
  \draw[llgluon] (-2.08,0.51)..controls (-2.08,0.74) and (-1.85,0.85)..(-1.45,0.85);
  \draw[fill=white,very thick,lllooparrows] (-2.08,0.15) circle (0.36);
  \node[font=\normalsize] at (-2.08,0.15) {$Q$};
  \node[lloperator] at (-1.45,-1.18) {};
  \node[lloperator] at (1.45,-1.18) {};
  \node[llvertex] at (-1.45,-0.55) {};
  \node[llvertex] at (-1.45,0.85) {};
  \node[font=\small,anchor=east] at (-1.60,1.38) {$q(p)$};
  \node[font=\small,anchor=west] at (1.60,1.38) {$q(p)$};
 \end{tikzpicture}\\[1mm]
 (b) Quark-line loop correction
 \end{minipage}

 \medskip
 \begin{minipage}[t]{0.49\textwidth}\centering
 \begin{tikzpicture}[x=1.20cm,y=1.12cm]
  \draw[very thick,llmidarrow] (-1.45,-1.18)--(-1.45,0.67);
  \draw[very thick,llmidarrow] (-1.45,0.67)--(-1.45,1.53);
  \draw[very thick,llmidarrow] (1.45,1.53)--(1.45,-1.18);
  \draw[llwilson,llwilsonarrow] (-1.45,-1.18)--(1.45,-1.18);
  \draw[llparent] (-2.03,-1.70)--(-1.64,-1.36);
  \node[font=\small,anchor=east] at (-2.04,-1.55) {$K$};
  \draw[llparent] (1.64,-1.36)--(2.03,-1.70);
  \node[font=\small,anchor=west] at (2.04,-1.55) {$K$};
  \draw[llgluon] (-1.45,0.67)--(-1.09,0.09);
  \draw[llgluon] (-0.67,-0.59)--(-0.30,-1.18);
  \draw[fill=white,very thick,lllooparrows] (-0.88,-0.25) circle (0.40);
  \node[font=\normalsize] at (-0.88,-0.25) {$Q$};
  \draw[llcut] (0,-1.52)--(0,1.76);
  \node[lloperator] at (-1.45,-1.18) {};
  \node[lloperator] at (1.45,-1.18) {};
  \node[llvertex] at (-1.45,0.67) {};
  \node[llvertex] at (-0.30,-1.18) {};
  \node[font=\small,anchor=east] at (-1.60,1.38) {$q(p)$};
  \node[font=\small,anchor=west] at (1.60,1.38) {$q(p)$};
 \end{tikzpicture}\\[1mm]
 (c) Wilson-line loop correction
 \end{minipage}\hfill
 \begin{minipage}[t]{0.49\textwidth}\centering
 \begin{tikzpicture}[x=1.20cm,y=1.12cm]
  \draw[very thick,llmidarrow] (-1.45,-1.18)--(-1.45,0.67);
  \draw[very thick,llmidarrow] (-1.45,0.67)--(-1.45,1.53);
  \draw[very thick,llmidarrow] (1.45,1.53)--(1.45,-1.18);
  \draw[llwilson,llwilsonarrow] (-1.45,-1.18)--(1.45,-1.18);
  \draw[llparent] (-2.03,-1.70)--(-1.64,-1.36);
  \node[font=\small,anchor=east] at (-2.04,-1.55) {$K$};
  \draw[llparent] (1.64,-1.36)--(2.03,-1.70);
  \node[font=\small,anchor=west] at (2.04,-1.55) {$K$};
  \draw[llgluon] (-1.45,0.67)--(-0.353,0.088);
  \draw[llgluon] (0.218,-0.436)--(0.70,-1.18);
  \draw[fill=white,very thick,lllooparrows] (0,-0.10) circle (0.40);
  \draw[llcut] (0,-1.52)--(0,1.76);
  \node[lloperator] at (-1.45,-1.18) {};
  \node[lloperator] at (1.45,-1.18) {};
  \node[llvertex] at (-1.45,0.67) {};
  \node[llvertex] at (0.70,-1.18) {};
  \node[font=\normalsize,anchor=west] at (0.44,-0.04) {$Q$};
  \node[font=\small,anchor=east] at (-1.60,1.38) {$q(p)$};
  \node[font=\small,anchor=west] at (1.60,1.38) {$q(p)$};
 \end{tikzpicture}\\[1mm]
 (d) Wilson-line real correction
 \end{minipage}
 \caption{Non-vanishing squared cut diagrams, up to complex conjugation, for the $\alpha_s^2$ $q\rightarrow q$
 contribution. The dotted line crosses the Wilson line in every panel. The open vertical legs represent the observed light quark, whose momentum is not integrated over.}
 \label{fig:ll-topologies}
\end{figure}
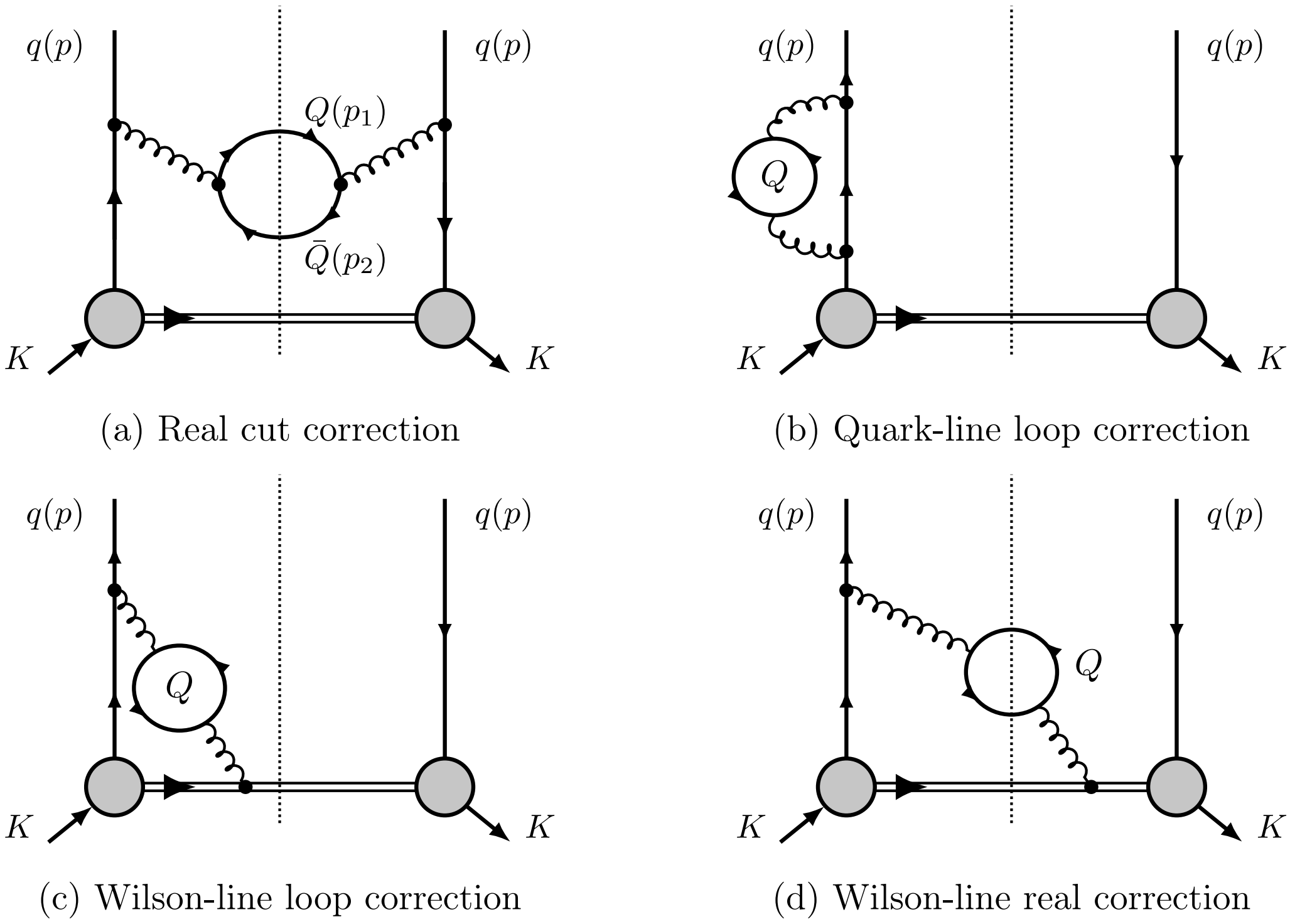

Let $K$ be the momentum entering the operator, and $p$ the momentum of the observed massless quark. In the double-real contribution, we consider the process
\begin{align}
    q^*(K)\rightarrow q(p)+Q(p_1)+\bar Q (p_2)\,,
\end{align}
where $K=p_1+p_2+p$ by momentum conservation. We introduce $p_{12}=p_1+p_2$, the momentum of the heavy-quark pair, and the momentum fraction
\begin{align}
    z=\frac{n\cdot p}{n \cdot K}\,.
\end{align}

The non-vanishing squared cut diagrams, up to complex conjugation, are shown in \cref{fig:ll-topologies}, where we include both real and virtual topologies. In virtual corrections, the heavy-quark loop dresses the gluon propagator attached to the quark- and/or Wilson-line, with the latter absent in the light-cone gauge. For simplicity, in this short example we work in the light-cone gauge where explicit Wilson-line emissions disappear and only two diagrams remain. We stress that we have verified that the same result for the light-quark pFF is obtained in Feynman gauge. The real contribution is
\begin{align}\label{eq:RBqq}
    {\cal R}^{\mathrm B}_{qq}(z,m,\mu)
 &=\frac{1}{8\pi} (4\pi\hat\alpha_s)^2C_FT_R\int \frac{\rmd K^2}{n\cdot K}\int\!\rmd\Phi_3(z)\,
   \frac{{\cal N}_{qq}}{(K^2)^2(p_{12}^2)^2},
\end{align}
with the coupling normalisation
\(\hat\alpha_s=\alpha_s\,\mu^{2\ep}(4\pi)^{-\ep}e^{\epsilon\gamma_E}\), and the numerator
\begin{align} \label{eq:ll-real-trace}
     {\cal N}_{qq}
 &=\operatorname{tr}\!\left[
   \slashed n\slashed K\gamma^\alpha\slashed p
   \gamma^\beta\slashed K\right]
   d_{\alpha\mu}(p_{12},n)d_{\beta\nu}(p_{12},n)\,
   \operatorname{tr}\!\left[
   (\slashed p_1+m)\gamma^\mu
   (\slashed p_2-m)\gamma^\nu\right].
\end{align}
We stress that we integrate over the parent virtuality $K^2$ as explicitly included in~\cref{eq:RBqq}. Here $\rmd \Phi_3(z)$ is the three-particle on-shell phase space, 
\begin{align}
 \rmd\Phi_3(z)={}&
 \prod_{r=p,p_1,p_2}
 \left[\frac{\rmd^d r}{(2\pi)^{d-1}}
       \delta_+(r^2-m_r^2)\right]\nonumber\\
 &\times(2\pi)^d\delta^{(d)}(K-p-p_1-p_2)
 \delta\!\left(z-\frac{n\cdot p}{n\cdot K}\right)\,,
 \label{eq:ll-measured-phase-space}
\end{align}
with $m_p=0$ and $m_{p_1}=m_{p_2}=m$, the heavy-quark mass.

\subsection{Phase space integration of the real component}
The integration of the real squared matrix element is straightforward and, in this simple case, can be performed without resorting to integration-by-parts (IBP) reduction. We denote by \(\xi\) the fraction of the pair's light-cone momentum carried by the heavy quark, which corresponds to the only longitudinal integration to be performed. The light-cone invariants can then be conveniently parametrised in terms of the variables \(z\) and \(\xi\),
\begin{align}
    &n\cdot p = z (n\cdot K)\,,\\
    &n\cdot p_1 = \xi(1-z) (n\cdot K)\,,\\
    &n\cdot p_2 = (1-\xi)(1-z) (n\cdot K)\,.
\end{align}
Due to the on-shell conditions, at fixed $z$, the remaining variables are $\xi$ and only two independent transverse vectors. For the transverse space, we use the total momentum of the heavy-quark pair, $p_{12\perp}$, and the relative transverse momentum, $k_\perp$, as parametrisation variables such that the transverse components of the two quarks read
\begin{align}
    &p_{1\perp}=\xi p_{12\perp}+k_{\perp}\,,\\
    &p_{2\perp}=(1-\xi)p_{12\perp}-k_{\perp}\,.
\end{align}
The integration in these physics-inspired variables is particularly simple. After performing the Dirac traces, we reduce transverse tensor numerators to scalar products due to the rotation symmetry in $d_\perp=2-2\epsilon$ dimensions, and we perform standard Euclidean integrals like the following,
\begin{align}
    T_{a,b}(\Delta)=\frac{1}{\pi^{1-\ep}}\int\!\rmd^{2-2\ep}\ell_\perp\,
 \frac{(\ell_\perp^2)^a}{(\ell_\perp^2+\Delta)^b}
 =\Delta^{1-\ep+a-b}
 \frac{\Gamma(a+1-\ep)\Gamma(b-a-1+\ep)}
 {\Gamma(1-\ep)\Gamma(b)}\,.
 \label{eq:ll-transverse-tadpole}
\end{align}
Here $\ell_\perp$ is a generic phase-space transverse component. Using the previous formula, we first proceed with the $p_{12\perp}$ integration, followed by $k_\perp$, and only $\xi$ remains. The terms we obtain reduce to Euler beta integrals of the form
\begin{align}
    \int_0^1\!\rmd \xi\,\xi^{A+B\ep}(1-\xi)^{C+D\ep}
 =\frac{\Gamma(1+A+B\ep)\Gamma(1+C+D\ep)}
 {\Gamma(2+A+C+(B+D)\ep)}\,.
 \label{eq:ll-euler-integral}
\end{align}
Expanding the result in \(\epsilon\), we obtain the poles and the finite remainder in the region \(0<z<1\). The behaviour in the \(z\to1\) limit is more delicate and requires a separate treatment, as discussed below.

\subsection{Endpoint extraction and rapidity regulator}\label{sec:rapidityreg}
The heavy pair can keep a fixed invariant mass while carrying a vanishing fraction $n\cdot p_{12}=(1-z)(n\cdot K)$. This limit corresponds to an arbitrarily large boost of the pair relative to the observed quark, giving rise to a $1/(1-z)$ singularity that is not regulated by either the generic dimensionality or the heavy-quark mass. Such rapidity divergences are characteristic of secondary massive-quark corrections to collinear matrix
elements~\cite{Gritschacher:2013pha,Pietrulewicz:2014qza,Hoang:2015iva,Pietrulewicz:2017gxc}. The rapidity pole cancels in the sum of the real and virtual contributions, while the remaining ultraviolet and infrared poles are regulated and subtracted within dimensional regularisation. Therefore, the real and virtual sectors require a common endpoint prescription to regulate the rapidity singularity. We first provide a prescription for computing the endpoint contribution directly from the diagrams, followed by a shortcut based on sum-rule properties of the result.

To determine the endpoint from a direct Feynman calculation, the real and virtual cuts must share a rapidity regulator before either is integrated over its endpoint. In Feynman gauge, we can regulate each Wilson denominator with a common analytic parameter $\eta$ and scale $\nu$~\cite{Chiu:2012ir},
\begin{equation}
 \frac{1}{n\cdot p_{12}+\mathrm i0^+}\longrightarrow \frac{\nu^\eta}{(n\cdot p_{12}+\mathrm i0^+)^{1+\eta}}\,,
 \label{eq:ll-rapidity-regulator}
\end{equation}
where the causal prescription comes directly from the Collins--Soper rules for Wilson lines.
In light-cone gauge, the explicit Wilson-line vertices vanish, while the same endpoint contribution is carried by the axial propagator, which receives the same analytic weight as in~\cref{eq:ll-rapidity-regulator}. On a physical heavy-pair cut we insert a weight regulator on the phase space~\cite{Becher:2011dz}
\begin{align}
    \rmd \Phi_{Q\bar Q}(p_{12})\longrightarrow  \rmd \Phi_{Q\bar Q}(p_{12})\,\left(\frac{\nu}{n\cdot p_{12}}\right)^\eta\,,
\end{align}
with $n\cdot p_{12}=(1-z)(n\cdot K)>0$. The virtual heavy-quark loop space receives the same weight. We stress that the axial denominator of a propagator with loop momentum $\ell$ also requires a causal prescription: introducing a conjugate light-like vector $\bar n$, the Mandelstam–Leibbrandt prescription reads
\begin{align}
    \frac{1}{n\cdot \ell}\equiv \lim_{\delta\rightarrow 0^+}\frac{\bar n \cdot \ell}{(n\cdot \ell)(\bar n \cdot \ell)+{\rm i}\delta}\,.
\end{align}
In either gauge, the regulated endpoint is expanded as a distribution,
\begin{align}
     (1-z)^{-1-\eta}
 =-\frac{\delta(1-z)}{\eta}
  +\left[\frac{1}{1-z}\right]_++{\cal O}(\eta).
 \label{eq:ll-rapidity-distribution}
\end{align}
The real heavy-pair endpoint and the virtual corrections have opposite leading residues in the $\eta$ expansion in both gauges. After summing the contributions, we take the $\eta\rightarrow 0$ limit at fixed $\epsilon$, before the Laurent expansion in the dimensional parameter. We stress that, as in~\citere{Gehrmann:2022pzd}, we employ the same distributional expansion when expanding in the dimensional regulator. In particular, all plus-distribution terms are generated through the following expansion:
\begin{align}
    (1-z)^{-1+k\epsilon}=\frac{1}{k\epsilon}\delta(1-z)+\sum_n \frac{(k\epsilon)^n}{n!}\mathcal{P}_n(1-z)\,,
\end{align}
with
\begin{align}
    \mathcal{P}_n(1-z)=\left[\frac{\ln^n(1-z)}{1-z}\right]_+\,.
\end{align}

The quark-number sum rule provides a shorter route to the same coefficient, avoiding the explicit calculation of the virtual contribution and its combination with the unresolved real correction. After performing the collinear factorisation of the real correction at fixed finite \(z\), we write the ansatz
\begin{equation}
 d_{q\to q}^{(2)}(z,L)
 =C_F T_R\left[
 F_{\rm reg}(z,L)
 +A(L)\left[\frac{1}{1-z}\right]_+
 +C(L)\delta(1-z)\right]\,,
 \label{eq:ll-distribution-decomposition}
\end{equation}
with
\begin{align}
 L=\ln\frac{\mu^2}{m^2}\,.
\end{align}
The regular and singular parts of the fixed-$z$ result define the functions $F_{\rm reg}(z,L)$ and $A(L)$. The function $C(L)$ can be directly derived from the constraint that the heavy correction to the pFF cannot change the net number of light quarks,
\begin{align}
    \int_0^1\rmd z\, [d_{q\rightarrow q}^{(2)}(z,L)-d_{q\rightarrow \bar q}^{(2)}(z,L)]=\int_0^1\rmd z\, d_{q\rightarrow q}^{(2)}(z,L)=0\,,
\end{align}
where we used $d_{q\rightarrow \bar q}^{(2)}(z,L)\equiv0$. This constraint leads to
\begin{align}
    C(L)=-\int_0^1 \rmd z\, F_{\rm reg}(z,L)\,.
\end{align}
Obviously, when the quark-number sum rule is used to avoid an explicit rapidity regularisation, it can no longer provide an independent cross-check of the endpoint result. Nevertheless, the momentum-conservation sum rule provides an independent constraint involving the light-quark endpoint, as we show in~\cref{sec:checks}. However, the equality of the space-like and time-like endpoints at this order, discussed in~\cref{sec:spacelike}, could also be exploited as a shortcut to avoid introducing a rapidity regulator, while retaining both sum rules as independent checks. In summary, we have shown how rapidity regularisation can be avoided at NNLO. At N$^3$LO, however, we expect rapidity-singular cuts to arise also at finite values of \(z\). Endpoint constraints would then be insufficient to determine these bulk contributions, and an explicit rapidity regulator is therefore expected to be necessary for higher-order pFF determinations. Rapidity regulators are potentially required in our calculation only for the diagonal pFFs ($q\rightarrow q$, $Q\rightarrow Q$, and $g\rightarrow g$), since these are the only channels that allow heavy-quark splittings capable of developing rapidity singularities. In contrast, flavour conservation prevents such configurations from occurring in the off-diagonal pFFs at NNLO.

After having computed the bare pFF in dimensional regularisation, we can renormalise it via collinear factorisation, using the perturbative expansion in~\cref{eq:ll-collinear-subtraction}. The poles cancel, leading to a finite remainder that follows a time-like renormalisation-group flow. We verified the latter relation, providing a direct check of the \(L^2\) and \(L\) coefficients of the renormalised two-loop pFF.

We used Mathematica~\cite{Mathematica} to perform the symbolic manipulations and simplifications in this and all other channels.
\section{Results and checks}
\label{sec:paper-results}

In this section, we briefly discuss the NNLO coefficients of the heavy-quark components of the pFFs, $d_{a\rightarrow b}^{(2)}(z,L)$, for all channels, organised according to the initial state of the fragmentation transition. We consider light-quark-, heavy-quark- and gluon-induced processes that produce any quark, anti-quark or gluon in the final state. The anti-quark-initiated channels can be easily derived by charge conjugation. In all results, we perform the ultraviolet renormalisation of the strong coupling and the collinear renormalisation of the pFFs in the $\overline{\text{MS}}$ scheme, while we renormalise the heavy-quark mass on-shell.

\subsection{Light-quark-initiated channels}
We start by discussing the pFFs describing the fragmentation of a light quark into any parton. The diagonal coefficient $d_{q\rightarrow q}^{(2)}$ carries the unique colour factor $C_FT_R$, and its calculation has been described in detail in~\cref{sec:paper-representative-calculation}. We have performed the calculation in both Feynman and light-cone gauge. This coefficient provides the only ingredient needed to define the light-quark matching-threshold equation. We find agreement with the result in the erratum of~\citere{Biello:2024lightquark}. The regular function is logarithmic and, like the plus term, has weight at most two, while the endpoint contribution reaches weight three via standard constants like $\zeta_3$ and $L\pi^2$. It is simple to observe that no heavy-quark effects are present at NNLO in the transition process from a light quark $q$ to an anti-quark $\bar q$ or to a different light flavour. We report the first coefficients of $\mathcal D_{q\to q}$
\begin{align}
&d^{(0)}_{q\to q}(z) = \delta(1-z)\,, \\
&d^{(1)}_{q\rightarrow q}(z)=0\,,
\end{align}
and the first non-trivial coefficient
\begin{align}
d^{(2)}_{q\to q}(z) &= C_F T_R\,\bigg\{\Big[- \frac{z + 1}{3} + \frac{2}{3}\,\left[\frac{1}{1-z}\right]_+ + \frac{1}{2}\,\delta(1-z)\Big]\,L^2 + \Big[- \frac{2 \left(z^{2} + 1\right)}{3 (1-z)}\,\ln z \nonumber\\
&\quad \qquad + \frac{2 \left(11 z - 1\right)}{9} - \frac{20}{9}\,\left[\frac{1}{1-z}\right]_+ - \left(\frac{1}{6} + \frac{2}{9}\pi^{2}\right)\,\delta(1-z)\Big]\,L + \frac{z^{2} + 1}{6 (1-z)}\,\ln^{2} z \nonumber\\
&\quad \qquad + \frac{11 z^{2} - 12 z + 11}{9 (1-z)}\,\ln z - \frac{67 z - 11}{27} + \frac{56}{27}\,\left[\frac{1}{1-z}\right]_+ \nonumber\\
&\quad \qquad + \left(\frac{73}{72} + \frac{5}{27}\pi^{2} - \frac{2}{3}\zeta_3\right)\,\delta(1-z)\bigg\}\,.
\end{align}

The real topology of the $q\rightarrow q$ pFF is also shared with the $q\rightarrow Q$ pFF where the heavy quark is now the observed parton. In this channel, dimensional regularisation is sufficient due to the absence of rapidity virtual-real cancellations, and the integration can be easily performed with simple transverse integrations and Euler integrals of hypergeometric functions. For $d_{q\rightarrow Q}^{(2)}=d_{q\rightarrow \bar Q}^{(2)}$, we agree with eq.~(55) of~\citere{Melnikov:2004bm}. It contains dilogarithms and trilogarithms of the fragmentation variable $z$, up to weight three. 

For the $q\rightarrow g$ pFF, the only diagram at this order is the tree-level emission of a gluon with a heavy-quark loop on the external gluon. The tree-level splitting and one-loop insertion factorise, and while the latter yields a non-zero constant, the former is scaleless and integrates to zero. Therefore, the NNLO heavy-flavour correction to $d_{q\rightarrow g}^{(2)}$ vanishes. 

\subsection{Gluon-initiated channels}
The $g\rightarrow q$ pFF contains an off-shell heavy-quark bubble that dresses the light-pair cut and gives a $T_R^2$ contribution that tensor-reduces to one-loop bubble and tadpole integrals, followed by a straightforward transverse integration. The novel result is reported as follows,
\begin{align}
d^{(2)}_{g\to q}(z) &= T_R^2\,\bigg\{\frac{2 \left(2 z^{2} - 2 z + 1\right)}{3}\,L^2 + \Big[- \frac{4 \left(2 z^{2} - 2 z + 1\right)}{3}\,\ln z \nonumber\\
&\quad \qquad - \frac{4 \left(2 z^{2} - 2 z + 1\right)}{3}\,\ln(1-z) - \frac{4 \left(4 z^{2} - 4 z + 5\right)}{9}\Big]\,L + \frac{2 z^{2} - 2 z + 1}{3}\,\ln^{2} z \nonumber\\
&\quad \qquad + \frac{2 \left(2 z^{2} - 2 z + 1\right)}{3}\,\ln z \ln(1-z) + \frac{2 z^{2} - 2 z + 1}{3}\,\ln^{2}(1-z) \nonumber\\
&\quad \qquad - \frac{2 z^{2} - 2 z + 1}{3}\,\pi^{2} + \frac{2 \left(4 z^{2} - 4 z + 5\right)}{9}\,\ln z + \frac{2 \left(4 z^{2} - 4 z + 5\right)}{9}\,\ln(1-z) \nonumber\\
&\quad \qquad + \frac{8 \left(11 z^{2} - 11 z + 7\right)}{27}\bigg\}\,.
\end{align}

The $g\rightarrow Q$ pFF develops a more involved colour structure, with coefficients proportional to \(T_R^2\) and \(T_R^2 n_\ell\), arising from heavy- and light-quark fermion loops, respectively, and to \(C_F T_R\) and \(C_A T_R\), associated with the abelian and non-abelian real and virtual gluon corrections. Using reverse unitarity for the on-shell and phase-space constraints, we IBP-reduce all integrals using \textsc{Kira}~\cite{Maierhofer:2017gsa,Klappert:2020nbg,Lange:2025fba} with \textsc{Fermat}~\cite{Lewis:Fermat} to a basis of nine real and eight virtual scalar master integrals. Four of them are solved using differential equations supplemented by appropriate boundary conditions, while the remaining ones can be integrated directly, as they admit simple factorised or hypergeometric representations. We found agreement with the analytic expression of this pFF previously obtained in~\citere{Mitov:2004du}. We also report that the final result reaches weight three via dilogarithms and trilogarithms, and the Nielsen polylogarithm $S_{1,2}$ appears in the representation of the non-abelian component.

On the other hand, to the best of our knowledge, our manuscript presents the first computation of the $g\rightarrow g$ pFF. Its colour structure suggests the decomposition into terms proportional to $T_R^2$, $C_F T_R$ and $C_A T_R$. The first one is the simplest term, originating purely from one-particle cuts, and its renormalised remainder is proportional to $\delta(1-z)$ with a purely logarithmic correction that vanishes for $\mu=m$. For the $C_F T_R$ term, the real heavy-pair cut gives a regular function while the endpoint distributional contribution proportional to $\delta(1-z)$ comes from the two-loop on-shell gluon
field contribution, including the heavy-quark mass counterterm. The most difficult contribution is the term proportional to $C_A T_R$. Due to the appearance of rapidity singularities in the $g\rightarrow g$ channel and the absence of a reference in the literature for this channel, we have decided to compute it in both Feynman and light-cone gauge using the rapidity regulator described in~\cref{sec:rapidityreg} and find agreement after combining real and virtual corrections together. After strong simplifications, we obtain a compact expression for the $g\rightarrow g$ pFF that surprisingly can be written in terms of only ordinary logarithms.\footnote{We note that the same is true for its space-like counterpart in~\citeres{Buza:1995ie,Buza:1996wv}. Although the two results cannot be trivially linked by reciprocity relations, the reciprocity connection does imply that if one can be written in terms of only ordinary logarithms, then so can the other.} Since the second-order contribution is computed here for the first time, we explicitly report the first perturbative coefficients of $\mathcal D_{g\to g}(z)$,
\begin{align}
d^{(0)}_{g\to g}(z) &= \delta(1-z)\,,\\
d^{(1)}_{g\to g}(z) &= T_R\,\Big[- \frac{2}{3}\,\delta(1-z)\Big]\,L\,,\\
d^{(2)}_{g\to g}(z) &= C_F T_R\,\bigg\{\Big[2 \left(z + 1\right)\,\ln z + \frac{(1-z) \left(4 z^{2} + 7 z + 4\right)}{3 z}\Big]\,L^2 + \Big[- 2 \left(z + 1\right)\,\ln^{2} z \nonumber\\
&\quad \qquad + \frac{2 \left(8 z^{2} + 9 z - 3\right)}{3}\,\ln z + \frac{2 (1-z) \left(44 z^{2} - 19 z + 8\right)}{9 z} - \delta(1-z)\Big]\,L \nonumber\\
&\quad \qquad - \frac{z + 1}{3}\,\ln^{3} z - \frac{16 z^{3} + 33 z^{2} + 15 z + 16}{6 z}\,\ln^{2} z \nonumber\\
&\quad \qquad + \frac{4 \left(3 z^{3} - 81 z^{2} - 27 z - 23\right)}{9 z}\,\ln z - \frac{2 (1-z) \left(283 z^{2} + 283 z + 175\right)}{27 z} \nonumber\\
&\quad \qquad - \frac{15}{4}\,\delta(1-z)\bigg\} \nonumber\\
&\quad + C_A T_R\,\bigg\{\Big[- \frac{2 \left(z^{3} - z^{2} + 2 z - 1\right)}{3 z} + \frac{2}{3}\,\left[\frac{1}{1-z}\right]_+\Big]\,L^2 \nonumber\\
&\quad \qquad + \Big[- \frac{4 \left(2 z^{4} - 5 z^{3} + 6 z^{2} - 3 z + 2\right)}{3 (1-z) z}\,\ln z + \frac{2 \left(23 z^{3} - 19 z^{2} + 29 z - 23\right)}{9 z} \nonumber\\
&\quad \qquad - \frac{20}{9}\,\left[\frac{1}{1-z}\right]_+ - \frac{4}{3}\,\delta(1-z)\Big]\,L + \frac{4 z^{4} - 11 z^{3} + 12 z^{2} - 5 z + 4}{3 (1-z) z}\,\ln^{2} z \nonumber\\
&\quad \qquad + \frac{46 z^{4} - 97 z^{3} + 90 z^{2} - 65 z + 46}{9 (1-z) z}\,\ln z + \frac{1}{3}\,\ln(1-z) \nonumber\\
&\quad \qquad - \frac{139 z^{3} - 101 z^{2} + 193 z - 175}{27 z} + \frac{56}{27}\,\left[\frac{1}{1-z}\right]_+ + \frac{5}{18}\,\delta(1-z)\bigg\} \nonumber\\
&\quad + T_R^2\,\Big[\frac{4}{9}\,\delta(1-z)\Big]\,L^2\,.
\end{align}

\subsection{Heavy-quark-initiated channels}
The $Q\rightarrow q$ (or $Q\rightarrow \bar q$) pFF is proportional to $C_F T_R$ and easily reduces to five Euler hypergeometric integrals after the transverse
integrations. The final result reaches weight three and reads as
\begin{align}
d^{(2)}_{Q\to q}(z) &= C_F T_R\,\bigg\{\Big[- \left(z + 1\right)\,\ln z - \frac{(1-z) \left(4 z^{2} + 7 z + 4\right)}{6 z}\Big]\,L^2 + \Big[3 \left(z + 1\right)\,\ln^{2} z \nonumber\\
&\quad \qquad - \frac{8 z^{3} + 15 z^{2} - 3 z - 8}{3 z}\,\ln z - \frac{(1-z) \left(2 z^{2} + 5 z - 2\right)}{z}\Big]\,L - \frac{13 \left(z + 1\right)}{6}\,\ln^{3} z \nonumber\\
&\quad \qquad - \frac{z + 1}{3}\,\pi^{2} \ln z - 2 \left(z + 1\right)\,\ln z \,\mathrm{Li}_{2}(1-z) - 4 \left(z + 1\right)\,S_{1,2}(1-z) \nonumber\\
&\quad \qquad + \frac{24 z^{3} + 51 z^{2} - 21 z - 32}{12 z}\,\ln^{2} z - \frac{(1-z) \left(4 z^{2} + 7 z + 4\right)}{18 z}\,\pi^{2} \nonumber\\
&\quad \qquad - \frac{(1-z) \left(4 z^{2} + 7 z + 4\right)}{3 z}\,\mathrm{Li}_{2}(1-z) + \frac{20 z^{3} + 87 z^{2} + 165 z - 36}{9 z}\,\ln z \nonumber\\
&\quad \qquad + \frac{(1-z) \left(400 z^{2} + 931 z + 112\right)}{54 z}\bigg\}\,.
\end{align}

The $C_FT_R$ contribution to $Q\rightarrow g$ is trivially obtained from the product of the NLO pFF and the one-loop gluon self-energy, and vanishes at $\mu=m$. The non-trivial contributions are the $C_F^2$ and $C_FC_A$ components from the two-gluon real cut and the one-loop correction to $Q^*\rightarrow Q+g$ splitting. IBP reduction with \textsc{Kira} yields a basis of six double-real and six real–virtual masters in total for these two colour factors. The final result reaches the third transcendental weight and contains dilogarithms and trilogarithms. By defining the splitting function
\begin{equation*}
p_{qg}(z)=\frac{1+(1-z)^2}{z}=\frac{2}{z}-2+z,
\end{equation*}
we report the analytic result for the first coefficients of the $Q\rightarrow g$ fragmentation function in the following:
\begin{align}
d^{(1)}_{Q\to g}(z) &= C_F\,\bigg\{p_{qg}(z)\,L - p_{qg}(z)\Big(2 \ln z + 1\Big)\bigg\}\,,\\
d^{(2)}_{Q\to g}(z) &= C_F T_R\,\bigg\{- \frac{2}{3}\,p_{qg}(z)\,L^2 + \frac{2}{3}\,p_{qg}(z)\Big(2 \ln z + 1\Big)\,L\bigg\} \nonumber\\
&\quad + C_F^2\,\bigg\{\Big[p_{qg}(z)\,\ln(1-z) - \frac{z - 2}{2}\,\ln z - \frac{z - 4}{4}\Big]\,L^2 \nonumber\\
&\quad \qquad + \Big[- \frac{1}{3}\,p_{qg}(z)\Big(12 \ln z \ln(1-z) - 3 \ln^{2}(1-z) + 2 \pi^{2} + 12 \mathrm{Li}_{2}(z)\Big) \nonumber\\
&\quad \qquad + \frac{z - 2}{2}\,\ln^{2} z + \frac{z - 16}{2}\,\ln z - \frac{4 (1-z)}{z}\,\ln(1-z) + \frac{12 z^{2} - 17 z + 10}{2 z}\Big]\,L \nonumber\\
&\quad \qquad + \frac{1}{6}\,p_{qg}(z)\Big(12 \ln^{2} z \ln(1-z) - 9 \ln z \ln^{2}(1-z) + \ln^{3}(1-z) \nonumber\\
&\quad \qquad - 3 \pi^{2} \ln(1-z) + 6 S_{1,2}(z)\Big) + \frac{z - 2}{12}\,\ln^{3} z - \frac{z - 2}{3}\,\pi^{2} \ln z \nonumber\\
&\quad \qquad - \left(z - 2\right)\,\ln z \mathrm{Li}_{2}(z) + \frac{2 \left(5 z^{2} - 10 z + 8\right)}{z}\,\mathrm{Li}_{3}(z) - \frac{2 \left(5 z^{2} - 10 z + 8\right)}{z}\,\zeta_3 \nonumber\\
&\quad \qquad - \frac{z - 40}{8}\,\ln^{2} z + \frac{3 z^{2} - 32 z + 32}{2 z}\,\ln z \ln(1-z) + \frac{4 z - 5}{2 z}\,\ln^{2}(1-z) \nonumber\\
&\quad \qquad - \frac{3 z^{2} - 12 z + 4}{6 z}\,\pi^{2} + \frac{7 z^{2} - 40 z + 32}{2 z}\,\mathrm{Li}_{2}(z) - \frac{3 \left(13 z - 27\right)}{4}\,\ln z \nonumber\\
&\quad \qquad - \frac{17 z - 16}{2 z}\,\ln(1-z) + \frac{47 z^{2} - 116 z + 76}{4 z}\bigg\} \nonumber\\
&\quad + C_F C_A\,\bigg\{\Big[- p_{qg}(z)\,\ln(1-z) + \frac{2 \left(z^{2} + z + 1\right)}{z}\,\ln z \nonumber\\
&\quad \qquad + \frac{(1-z) \left(4 z^{2} + 7 z + 31\right)}{6 z}\Big]\,L^2 + \Big[p_{qg}(z)\Big(6 \ln z \ln(1-z) - \ln^{2}(1-z) \nonumber\\
&\quad \qquad + 4 \mathrm{Li}_{2}(z)\Big) - 2\,p_{qg}(-z)\Big(\ln z \ln(1+z) + \mathrm{Li}_{2}(-z)\Big) \nonumber\\
&\quad \qquad - \frac{7 z^{2} + 6 z + 8}{z}\,\ln^{2} z + \frac{2 \left(z^{2} - z + 2\right)}{3 z}\,\pi^{2} + \frac{8 z^{3} + 9 z^{2} + 24 z - 74}{3 z}\,\ln z \nonumber\\
&\quad \qquad + \frac{4 (1-z)}{z}\,\ln(1-z) - \frac{2 z^{3} + 3 z^{2} - 57 z + 49}{3 z}\Big]\,L \nonumber\\
&\quad \qquad + \frac{1}{6}\,p_{qg}(z)\Big(12 \ln z \ln^{2}(1-z) - 33 \ln^{2} z \ln(1-z) - \ln^{3}(1-z) \nonumber\\
&\quad \qquad + 3 \pi^{2} \ln(1-z) - 6 S_{1,2}(z)\Big) + \frac{1}{6}\,p_{qg}(-z)\Big(15 \ln^{2} z \ln(1+z) \nonumber\\
&\quad \qquad - 6 \ln z \ln^{2}(1+z) + 6 \ln z \mathrm{Li}_{2}(-z) - \pi^{2} \ln(1+z) \nonumber\\
&\quad \qquad - 12 \ln(1+z) \mathrm{Li}_{2}(-z) + 18 \mathrm{Li}_{3}(-z) - 12 S_{1,2}(-z)\Big) \nonumber\\
&\quad \qquad + \frac{33 z^{2} + 26 z + 40}{6 z}\,\ln^{3} z + \frac{4 \left(2 z - 1\right)}{3 z}\,\pi^{2} \ln z + \frac{z^{2} + 10 z - 2}{z}\,\ln z \mathrm{Li}_{2}(z) \nonumber\\
&\quad \qquad - \frac{11 z^{2} + 2 z + 14}{z}\,\mathrm{Li}_{3}(z) + \frac{11 z^{2} - 8 z + 14}{z}\,\zeta_3 \nonumber\\
&\quad \qquad - \frac{24 z^{3} + 15 z^{2} + 24 z - 308}{12 z}\,\ln^{2} z + \frac{4 z^{3} - 3 z^{2} + 60 z - 70}{3 z}\,\ln z \ln(1-z) \nonumber\\
&\quad \qquad - \frac{\left(z + 2\right)^{2}}{z}\,\ln z \ln(1+z) + \frac{z^{2} - 8 z + 9}{4 z}\,\ln^{2}(1-z) \nonumber\\
&\quad \qquad - \frac{16 z^{3} + 9 z^{2} + 72 z - 76}{36 z}\,\pi^{2} - \frac{\left(z + 2\right)^{2}}{z}\,\mathrm{Li}_{2}(-z) \nonumber\\
&\quad \qquad + \frac{8 z^{3} - 15 z^{2} + 96 z - 116}{6 z}\,\mathrm{Li}_{2}(z) - \frac{64 z^{3} + 228 z^{2} + 897 z - 426}{18 z}\,\ln z \nonumber\\
&\quad \qquad + \frac{z^{2} + 8 z - 8}{2 z}\,\ln(1-z) + \frac{340 z^{3} + 693 z^{2} - 360 z - 646}{54 z}\bigg\}\,.
\end{align}

The remaining heavy-quark-initiated pFFs are already known from~\citere{Melnikov:2004bm}, in particular the $Q\rightarrow Q$ and $Q\rightarrow \bar Q$ channels. For a further validation of our pipeline, we have recomputed them, finding agreement with~\citere{Melnikov:2004bm}. Starting with the diagonal channel, the $d_{Q\rightarrow Q}^{(2)}$ pFF contains $C_F^2$, $C_FC_A$, $C_F T_R$ and $C_F T_Rn_\ell$ terms. The resolved
two-gluon, light-pair and heavy-pair cuts IBP-reduce to four, one and five masters, respectively. The massive-pair masters follow from direct phase-space representations. We find six real–virtual masters, which are related to those for the $Q\rightarrow g$ channel. Therefore, the calculation of the $Q\rightarrow Q$ pFF allows a validation of the masters used also in novel contributions. In the $C_F T_R$ component, we again observe the need for a rapidity regulator to extract the $\delta(1-z)$ component, unless sum-rule constraints are used to avoid it. We obtain terms up to weight four in the distributional contribution and up to weight three in the regular part, involving only dilogarithms and trilogarithms. We underline that the \(C_F T_R n_\ell\) sector has a simpler structure, containing functions only up to weight two. The $Q\rightarrow \bar Q$ transition at NNLO is not rapidity singular, with weight-three functions that describe the $C_F T_R$ and the $C_F(C_F-C_A/2)$ interference terms.

\subsection{Checks}\label{sec:checks}
We start with the sum-rule checks associated with net quark-number conservation, which constrain the first Mellin moment of the pFFs. For a generic parton $a$ fragmenting into a quark with flavour $f$, we have
\begin{align}
    \int_0^1 \rmd z \, \left[d^{(2)}_{a\rightarrow f}(z,m,\mu)-d^{(2)}_{a\rightarrow \bar f}(z,m,\mu)\right]=0\,.\label{eq:netsumrule}
\end{align}
For the gluon-initiated pFFs, such a sum rule does not yield an additional constraint due to the charge conjugation rule, $d_{g\rightarrow f}^{(2)}=d_{g\rightarrow \bar f}^{(2)}$, for light or heavy-quark flavour $f$.
The two non-trivial constraints from~\cref{eq:netsumrule} are
\begin{align}
    &\int_0^1 \rmd z \, d^{(2)}_{q\rightarrow q}(z,m,\mu)=0\,,\label{eq:SR:l2l}\\
    &\int_0^1 \rmd z \, \left[d^{(2)}_{Q\rightarrow Q}(z,m,\mu)-d^{(2)}_{Q\rightarrow \bar Q}(z,m,\mu)\right]=0\,,
\end{align}
where in the first equation we used the absence of heavy-quark contributions in the $q\rightarrow \bar q$ fragmentation process at NNLO. The constraint in~\cref{eq:SR:l2l} can be used to avoid the rapidity regulator and constrain the $\delta(1-z)$ piece in the $q\rightarrow q$ pFF.

The second set of sum rules we can check is based on momentum conservation and constrains the second Mellin moment of the pFFs. They read as follows
\begin{align}
    &\int_0^1 \rmd z\,z\,\left[d_{q\rightarrow q}^{(2)}(z,m,\mu)+2 d_{q\rightarrow Q}^{(2)}(z,m,\mu)\right]=0\,,\\
    &\int_0^1 \rmd z\,z\,\left[d_{g\rightarrow g}^{(2)}(z,m,\mu)+2 d_{g\rightarrow Q}^{(2)}(z,m,\mu)+2n_\ell d_{g\rightarrow q}^{(2)}(z,m,\mu)\right]=0\,,\\
    &\int_0^1 \rmd z\,z\,\left[d_{Q\rightarrow Q}^{(2)}(z,m,\mu)+d_{Q\rightarrow \bar Q}^{(2)}(z,m,\mu)+d_{Q\rightarrow g}^{(2)}(z,m,\mu)+2n_\ell d_{Q\rightarrow q}^{(2)}(z,m,\mu)\right]=0\,.
\end{align}
We verified that the above sum rules hold separately for each colour structure and for each power of $L=\ln(\mu^2/m^2)$, including the constant term.

Finally, all mass-logarithmic terms, encoded in $L=\ln(\mu^2/m^2)$, are benchmarked by verifying the system of renormalisation-group equations in~\cref{eq:RGE} for each partonic channel.

\subsection{Space-like--to--time-like reciprocity at threshold}\label{sec:spacelike}
In this short section, we highlight some observations based on a comparison between space-like and time-like matching conditions. The kinematical crossing between the two configurations is theoretically interesting, while establishing a clear connection between the perturbative threshold contributions in the two regimes remains challenging.\footnote{Space-like--to--time-like reciprocity relations for other components of DGLAP evolution, in particular the splitting functions, have been studied in~\citeres{Dokshitzer:2005bf,Chen:2020uvt}.} Although we leave a complete understanding of this connection to future studies, here we highlight the simplest relations we can identify between threshold effects in the space-like and time-like regimes in diagonal channels, and their origin. In $d_{q\rightarrow q}^{(2)}$ and $d_{g\rightarrow g}^{(2)}$, we observe that the distributional term $1/[1-z]_+$ comes from real emission of a heavy pair carrying
a small longitudinal momentum fraction $1-z$. The emission is governed at leading power by the eikonal factor $p^\mu/(p\cdot p_{12})$, with $p$ the emitter momentum, which is invariant under crossing. Therefore, we expect, and observe, the same plus coefficient for these two diagonal channels between space-like OMEs and our pFFs. 

In both diagonal channels with a massless parent, the space-like and time-like real-emission contributions have the same endpoint structure, and thus the same plus-distribution coefficients. Since the virtual corrections also coincide, we verify that the full $\delta(1-z)$ coefficients in $d_{q\rightarrow q}^{(2)}$ and $d_{g\rightarrow g}^{(2)}$ agree with the corresponding space-like results in Appendix B of~\citere{Buza:1996wv}.

In fact, a much stronger statement is true for the transition $q\to q$ at NNLO: the time-like and space-like matching kernels are identical. This follows from the particularly simple structure of the corresponding calculations. Indeed, the purely virtual corrections are trivially identical. The only other correction at NNLO is the emission of a heavy-quark pair, whose invariant mass is integrated over. This can be modelled as the emission of a single massive gluon, and for single emissions, space-like and time-like results agree, as is the case for e.g.~the NLO matching conditions and the leading-order splitting functions. At N$^3$LO, we expect that the space-like and time-like matching kernels for this transition will no longer be identical.

As shown in~\citere{Gardi:2005yi} from the factorisation in the large Mellin-moment ($N$) regime, the threshold behaviour for the $Q\to Q$ matching kernels is described by a Sudakov factor common to the two kinematical regimes. This could already be confirmed explicitly through NNLO using the results of~\citere{Melnikov:2004bm}.

\subsection{Numerical impact}

\begin{figure}[t!]
    \centering
    \includegraphics[width=\linewidth]{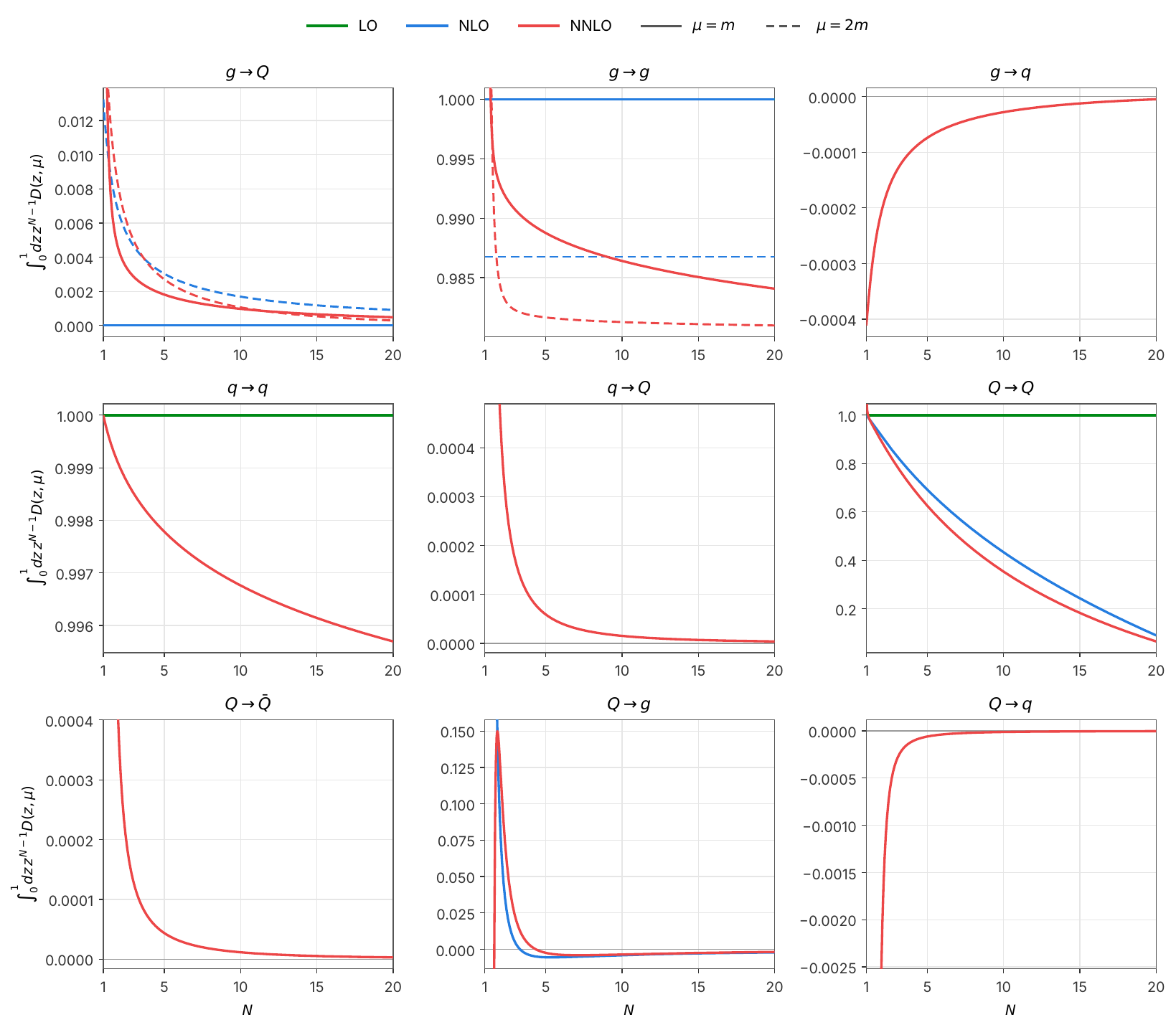}
    \caption{Mellin moments of the pFFs through NNLO for $\mu=m = m_b$, $n_\ell = 4$. Curves that leave the frame as $N\to1$ diverge there (small-$z$ behaviour $1/z$). The NLO corrections to the $g\to Q$ and $g\to g$ pFFs are zero for $\mu=m$. For these pFFs, we show a second set of curves for $\mu=2m$. We use $m_b = 4.78$ GeV, $\alpha_s(m_b) = 0.2159$, $\alpha_s(2m_b) = 0.1801$.}
    \label{fig:Nspace}
\end{figure}

\begin{figure}[t!]
    \centering
    \includegraphics[width=\linewidth]{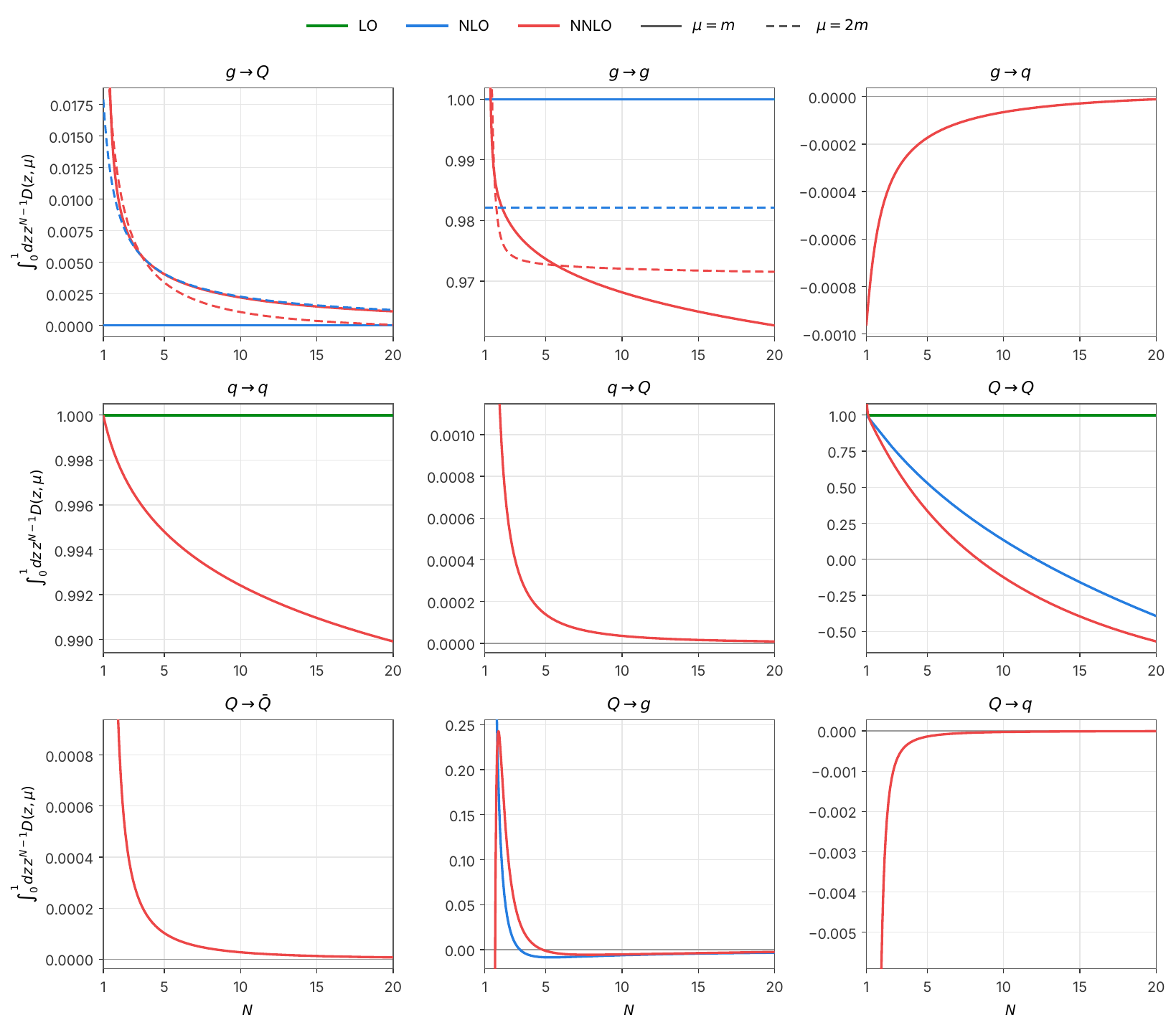}
    \caption{Mellin moments of the pFFs through NNLO for $\mu=m = m_c$, $n_\ell = 3$. Curves that leave the frame as $N\to1$ diverge there (small-$z$ behaviour $1/z$). The NLO corrections to the $g\to Q$ and $g\to g$ pFFs are zero for $\mu=m$. For these pFFs, we show a second set of curves for $\mu=2m$. We use $m_c = 1.67$ GeV, $\alpha_s(m_c) = 0.3305$, $\alpha_s(2m_c) = 0.2436$.}
    \label{fig:Nspacec}
\end{figure}

\begin{figure}[t!]
    \centering
    \includegraphics[width=\linewidth]{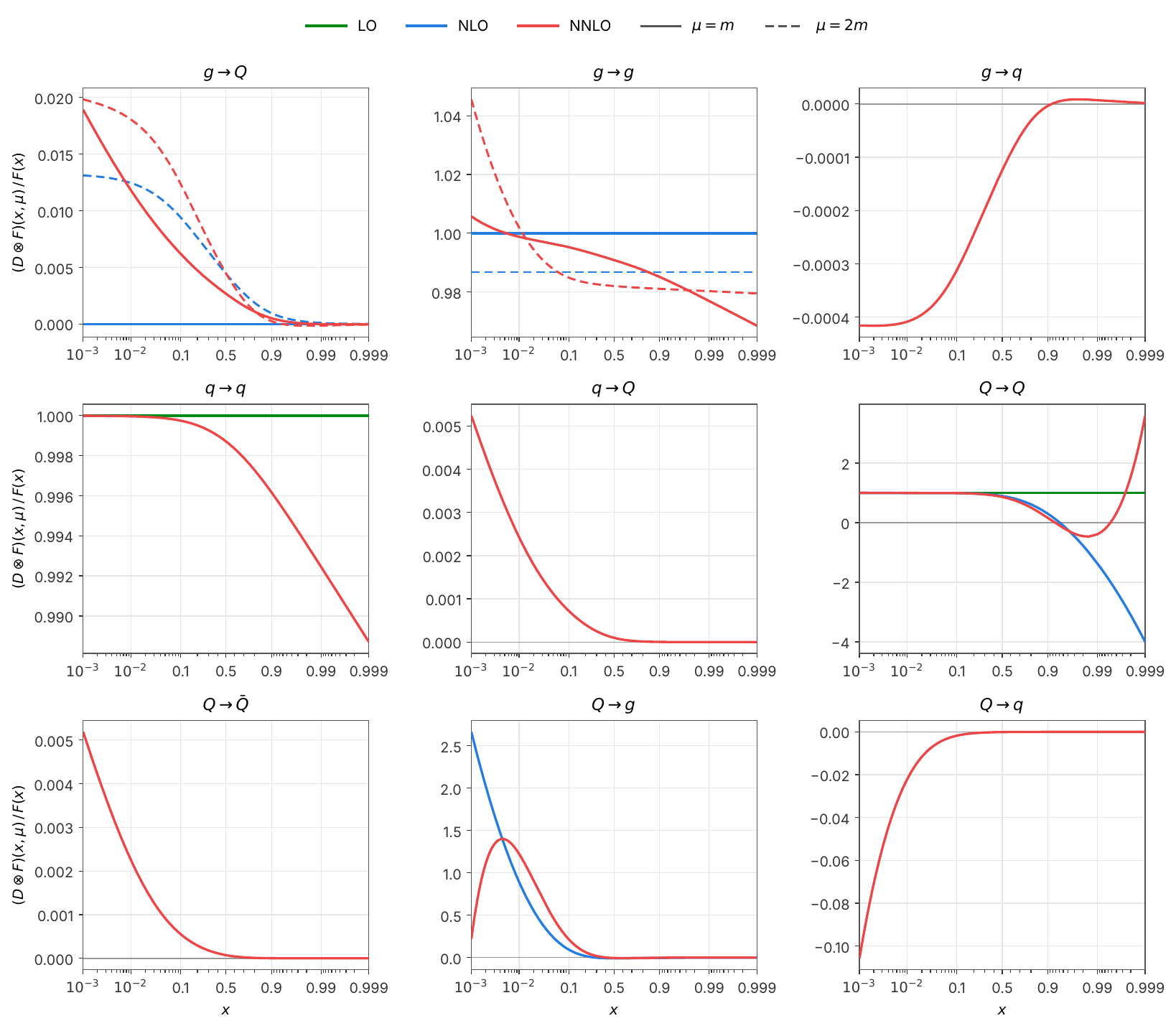}
    \caption{Convolution of the pFFs with the test function $F(x) = (1 - x)/x$, divided by $F$: $(\mathcal D\otimes F)(x)/F(x)$. We show all curves through NNLO for $\mu=m = m_b$, $n_\ell = 4$. The NLO corrections to the $g\to Q$ and $g\to g$ pFFs are zero for $\mu=m$. For these pFFs, we show a second set of curves for $\mu=2m$. We use $m_b = 4.78$ GeV, $\alpha_s(m_b) = 0.2159$, $\alpha_s(2m_b) = 0.1801$.}
    \label{fig:xspace}
\end{figure}

\begin{figure}[t!]
    \centering
    \includegraphics[width=\linewidth]{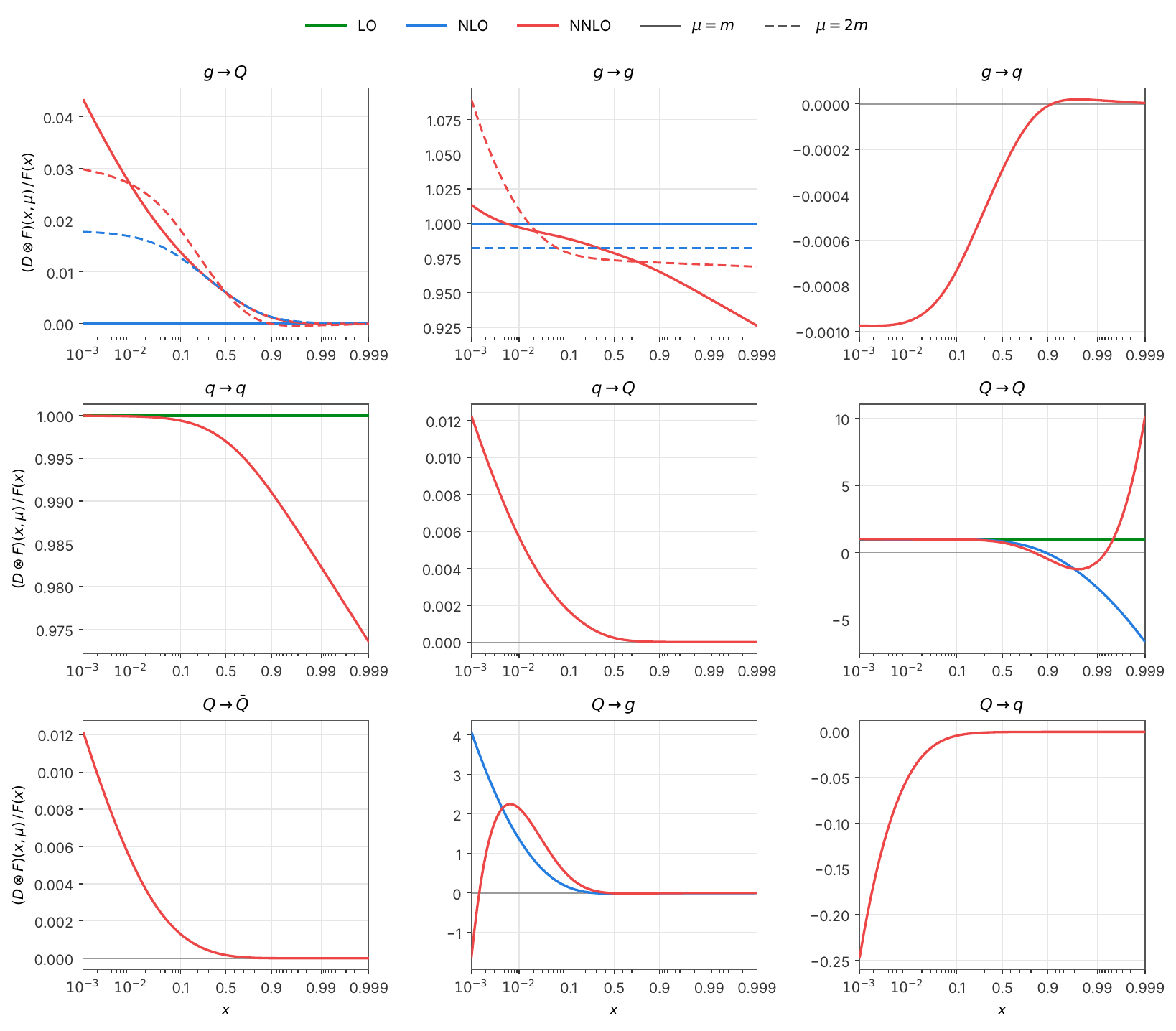}
    \caption{Convolution of the pFFs with the test function $F(x) = (1 - x)/x$, divided by $F$: $(\mathcal D\otimes F)(x)/F(x)$. We show all curves through NNLO for $\mu=m = m_c$, $n_\ell = 3$. The NLO corrections to the $g\to Q$ and $g\to g$ pFFs are zero for $\mu=m$. For these pFFs, we show a second set of curves for $\mu=2m$. We use $m_c = 1.67$ GeV, $\alpha_s(m_c) = 0.3305$, $\alpha_s(2m_c) = 0.2436$.}
    \label{fig:xspacec}
\end{figure}

To study the numerical impact of the newly computed NNLO corrections to the time-like matching conditions, we show the Mellin moments of all nine non-trivial pFFs through NNLO in~\cref{fig:Nspace} for the bottom-quark threshold and in~\cref{fig:Nspacec} for the charm-quark threshold. For the transitions $g\to q$, $g\to Q$, $q\to Q$, $Q\to \bar Q$ and $Q\to q$, the pFF evaluated at $\mu=m$ is non-zero for the first time at NNLO. Numerically, they correspond to very small effects: for $N>2$, they evaluate to a few permille at most. The effect of $g\to q$ will likely be very small in typical FF fits, since gluon and light-quark FFs are of the same order of magnitude. The $Q\to \bar Q$ and $Q\to q$ pFFs will likely only be relevant in situations where the heavy-quark partonic cross section is enhanced w.r.t.~other partonic channels, while the $g\to Q$ and $q\to Q$ pFFs will only give noticeable contributions in cases where the non-perturbative FF of the heavy quark is not suppressed. For $g\to g$ and $q\to q$, which get non-trivial corrections for $\mu=m$ first at NNLO, the corrections are on the order of a few permille to $1.6\%$ for $2<N<20$ for the bottom-quark threshold, while they can reach up to 4\% for the charm-quark threshold. These effects will directly translate to $\mathcal{O}(1\%)$ effects on the FFs, since the light-quark and gluon FFs constitute the dominant contributions. The NNLO corrections are large for $Q\to Q$ ($Q\to g$) at large (small) values of $N$ due to soft-gluon effects. This is the known poor perturbative convergence of the $Q\to Q$ pFFs, which was already established 20 years ago. All these observations largely translate to~\cref{fig:xspace,fig:xspacec}, where the impact of the higher-order corrections to the pFFs is shown by convolving the distribution-valued pFFs with a test function $F(x)=(1-x)/x$. This test function was chosen to mimic the typical behaviour of light-hadron FFs.

\subsection{Ancillary files}
The complete first- and second-order coefficients in the coupling expansion $\alpha_s(\mu)/(2\pi)$ of the pFFs are supplied as Mathematica expressions under \texttt{anc/order1} and \texttt{anc/order2}, respectively. We stress that only some of the second-order pFFs are new, while we collect the full one- and two-loop set in the ancillary files for completeness. The full set of time-like threshold kernels is therefore readily available for incorporation into the DGLAP evolution kernels of fragmentation function fits within variable-flavour-number-scheme frameworks.

\section{Conclusions}
\label{sec:paper-conclusions}
We have presented the first calculation of the full set of unpolarised time-like heavy-quark threshold matching conditions for fragmentation functions through NNLO in QCD. Rather than extracting the matching conditions by comparing cross sections with and without massive quarks, we instead identify the time-like matching kernels as perturbative fragmentation functions and use the Collins--Soper definition of fragmentation functions to compute them in a process-independent manner. We find the latter strategy significantly more efficient than the former, as it reduces both the number of integrals that need to be computed and their complexity to the bare minimum. We expect the simplicity of the approach based on the operator definitions of perturbative fragmentation functions to make it the most direct route to computing the N\(^3\)LO time-like matching conditions in future work.

For transitions into a heavy quark and for the transition of a light quark into itself at NNLO QCD, we have reproduced the results of \citeres{Melnikov:2004bm,Mitov:2004du} and \citere{Biello:2024lightquark}, respectively. The NNLO corrections for all other transitions are new. As a validation of these results, we have verified that they satisfy the time-like DGLAP evolution equations, as well as quark-number-conservation and momentum sum rules. We further checked that the same results are obtained in Feynman gauge and light-cone gauge. We have also confirmed that the threshold behaviour of the diagonal-channel kernels matches that of the space-like matching kernels. We provide our results in machine-readable form in the ancillary files.

Together with the known NNLO time-like splitting functions~\cite{Mitov:2006ic,Moch:2007tx,Almasy:2011eq,Chen:2020uvt}, the complete set of process-independent ingredients needed to evolve fragmentation functions in the variable-flavour-number scheme at NNLO is now known. It is thus now possible to consistently evaluate a single set of fragmentation functions across heavy-quark thresholds with NNLO precision. We expect our results will be used in future fits of fragmentation functions at NNLO. Numerically, we find that the newly computed NNLO corrections are at most about \(1.6\%\) at the bottom-quark threshold for phenomenologically relevant values of the momentum fraction, while for the charm-quark threshold the corrections can reach about $4\%$. Correctly accounting for these effects is a crucial step on the path to achieving percent-level precision in fragmentation function determinations.

\paragraph{Acknowledgments.}
We are grateful to Leonardo Bonino for his collaboration in the early stages of the project. C.B. acknowledges funding from the
Swiss National Science Foundation, grant 10010632. T.G. has been supported by STFC consolidated HEP theory grants ST/T000694/1 and ST/X000664/1.
The work of M.N. was supported by the European Research Council (ERC) under the European Union's Horizon 2020 research and innovation program grant agreement 101019620 (ERC Advanced Grant TOPUP).

\paragraph{AI statement.}
The ideas and calculations are the authors' own. Towards the end of the project, large language models were becoming increasingly proficient at symbolic calculations, and we benchmarked them on our results. Codex Astra 6.2 reproduced all our results after learning the method from our \LaTeX{} notes and a notebook performing the calculation for one channel in light-cone gauge. Claude Opus 5.5 independently reproduced them in Feynman gauge, guided only by our prompts, without access to any notebook.

\bibliographystyle{JHEP}
\bibliography{fragmentation}

\end{document}